\documentclass[manuscript,nonacm]{acmart}

\usepackage{amsmath}
\usepackage{color, soul, xcolor}  %
\usepackage{colortbl}
\usepackage{arydshln}
\usepackage{booktabs} %
\usepackage{enumitem}
\usepackage[font={footnotesize}]{caption}
\usepackage{listings}
\usepackage{balance}
\usepackage{makecell}
\usepackage[normalem]{ulem} %
\usepackage{multirow}
\usepackage{tabularx}
\usepackage{longtable}
\usepackage{romannum}
\AtBeginDocument{\pagenumbering{arabic}}
\usepackage{textcomp}
\usepackage[T1]{fontenc}
\usepackage{newfloat}
\usepackage{tikz}
\usetikzlibrary{positioning}
\usetikzlibrary{tikzmark}
\usepackage[htt]{hyphenat}
\usepackage{float}
\definecolor{shadecolor}{gray}{0.97}
\usepackage[most]{tcolorbox}
\usepackage[linewidth=1pt]{mdframed}
\usepackage{array}
\usepackage{CJKutf8}
\usepackage{pifont}  %
\usepackage{subcaption}
\usepackage{url}
\usepackage{syntax}

\definecolor{keywordcolor}{rgb}{0.5, 0, 0.5}     %
\definecolor{stringcolor}{rgb}{0.2, 0.6, 0.2}    %
\definecolor{commentcolor}{rgb}{0.5, 0.5, 0.5}   %
\definecolor{backgroundcolor}{rgb}{0.95, 0.95, 0.92} %

\newcolumntype{C}[1]{>{\centering\arraybackslash}p{#1}}
\usepackage{wrapfig}
\usepackage{pythonhighlight}
\inputencoding{utf8} %
\newcommand{\CodeIn}[1]{{\small\textsc{#1}}}

\DeclareRobustCommand{\rev}[1]{{\color{revision}#1}}

\definecolor{mintbg}{rgb}{0.94, 1.0, 1.0} %

\newcommand{\MYROMAN}[1]{%
  \textup{\uppercase\expandafter{\romannumeral#1}}%
}
\newcommand{\Sum}[2]{\the\numexpr #1 + #2 \relax}

\newcommand{\ie}{i.e.}
\newcommand{\eg}{e.g.}

\newcommand{\nonterm}[1]{\textnormal{$\langle$\emph{#1}$\rangle$}}

\newcommand{\torch}{PyTorch}
\newcommand{\tf}{TensorFlow}
\newcommand{\np}{Numpy}
\newcommand{\sci}{SciPy}
\newcommand{\ulib}{Urllib}

\newcommand{\fan}{\textsc{Fandango}}
\newcommand{\tname}{\textsc{DoGFuzz}}
\newcommand{\sota}{SoTA} %

\newcommand{\circnum}[1]{\tikz[baseline=(char.base)]{
    \node[shape=circle,draw,inner sep=1pt,minimum size=1em] (char) {\small #1};}}

\newif\ifshowchanges
\showchangesfalse    %

\ifshowchanges
  \colorlet{blue}{blue}
\else
  \colorlet{blue}{black}
\fi

\newif\ifshowrevision
\showrevisionfalse
\ifshowrevision
  \definecolor{revision}{rgb}{0,0,1}
\else
  \definecolor{revision}{rgb}{0,0,0}
\fi

\begin{document}

\title{Leveraging API Documentation for Constraint-Aware Fuzzing}

\author{Facundo Molina}
\affiliation{
  \institution{Complutense University of Madrid}
  \city{Madrid}
  \country{Spain}
}

\author{Jos\'{e} Antonio Zamudio Amaya}
\affiliation{
  \institution{CISPA Helmholtz Center for Information Security}
  \city{Saarbrücken}
  \country{Germany}
}

\author{Alessandra Gorla}
\affiliation{
  \institution{IMDEA Software Institute}
  \city{Madrid}
  \country{Spain}
}

\author{Andreas Zeller}
\affiliation{
  \institution{CISPA Helmholtz Center for Information Security}
  \city{Saarbrücken}
  \country{Germany}
}

\begin{abstract}

Testing software libraries is challenging because APIs often impose complex, informally documented input constraints that are difficult to encode and maintain. This limits grammar-based and constraint-aware fuzzing, which rely on accurate specifications.

We present \tname{}, a documentation-guided approach that uses large language models (LLMs) to translate API documentation into input constraints for off-the-shelf grammar-based fuzzers.
On 1,100 Python APIs from several domains, \tname{} generates 11.1\% more valid inputs than plain grammar-based fuzzing
\rev{and explores more of the valid input space than a direct LLM baseline; its constraints reach 69.3\% precision and 70.7\% recall.}
On deep-learning libraries, it \rev{raises the pass rate from 46.5\% (DocTer) to 70.3\%,}
improves the pass rate of ACETest by \rev{11.5 percentage points,} and increases code coverage.
\rev{Compared with the LLM-based fuzzer Centaur, it generates valid inputs for 243--252 of 264 APIs (vs. 163) and ten times more distinct valid inputs.

On a scalability analysis, across 2,048 APIs, \tname{} generates grammars for 99.8\% and valid inputs for 1,010 (49.3\%) without manual tuning,
and exposes crashes in 25 PyTorch and TensorFlow APIs, including a previously unreported uninitialized-memory disclosure in TensorFlow, fixed upstream with our patch.}
These results show that LLM-based constraint extraction effectively enhances grammar-based fuzzing.

\end{abstract}

\maketitle

\section{Introduction}

Modern software systems increasingly rely on libraries that expose
complex APIs, whose correct behavior is essential for system
reliability. Testing such APIs poses a fundamental challenge:
generating meaningful inputs that satisfy non-trivial preconditions and
type constraints. These constraints are often informally documented,
incomplete, or scattered across natural-language documentation,
making them difficult to encode and maintain manually. As a result,
many automated testing techniques struggle to generate valid inputs,
wasting testing effort on invalid executions.

This challenge arises across a wide range of domains, including
numerical computing, data processing, networking, and machine learning.
It is especially pronounced in domains such as deep learning (DL),
where APIs often operate over structured data (e.g., tensors) and
require non-trivial relationships among multiple input parameters.
For instance, constraints may relate tensor shapes, data types, or
value ranges across parameters, substantially complicating input
generation.

DL libraries such as \tf{}~\cite{tensorflow2016} and
\torch{}~\cite{pytorch2019} exemplify this problem. These
libraries have become indispensable for building and deploying machine
learning models.
\rev{These libraries provide high-level abstractions and efficient
implementations of DL algorithms, enabling developers to build complex
models and applications.} However, the
presence of bugs in these libraries can have severe
consequences, ranging from degraded model performance to catastrophic
failures in safety-critical applications such as autonomous driving or
medical diagnostics. Thus, ensuring the reliability and robustness of
DL libraries through rigorous testing is essential.

To this end, researchers have proposed
various \emph{fuzzing} techniques~\cite{cradle2019, audee2021, lemon2020,
  nnsmith2023, neuri2023, Wei2022, dang2022, ivysyn2023, deng2023,
  DBLP:conf/issta/DengXPY023, deng2024large, pathfinder2025, centaur2026, FuzzGPT2024, flashfuzz2026} specific to this domain.
These techniques systematically generate inputs for DL operators
(APIs) and use some kind of oracle to detect bugs.  An important
aspect of DL APIs is that they often require their inputs to satisfy
certain \emph{constraints.}  For instance, the API
\CodeIn{torch.outer}~\cite{torch-outer}
from the \torch{} library, which computes the outer product of two
vectors, requires its \CodeIn{input} and \CodeIn{vec2} parameters to
be one-dimensional tensors.  In this domain, a tensor is an
$n$-dimensional array; a vector is a one-dimensional tensor whereas a
matrix is a two-dimensional tensor.  As these input constraints become
more complex, often specifying restrictions involving more than one
parameter, generating valid inputs for them becomes a challenging
task.  Thus, the effectiveness of testing techniques is limited by
their ability to produce inputs satisfying \rev{the APIs' input constraints.}

\rev{To improve valid-input generation, researchers have proposed techniques} to \emph{automatically} extract
input constraints for DL library APIs~\cite{Wei2022, deng2022,
  docter2022,acetest2023,deepconstr2024, pathfinder2025, centaur2026}.
Yet, existing methods struggle with either \emph{incomplete} constraint
extraction or \emph{low precision}, leading to the generation of
invalid inputs and inefficient use of fuzzing resources.
For instance, DocTer~\cite{docter2022}, a \sota{} black-box approach
that extracts constraints from documentation using rule-based parsing,
produces only 46.5\% valid inputs on average.
ACETest~\cite{acetest2023}, a \sota{} white-box approach
that extracts constraints from the input validation paths in the code,
\rev{produces valid inputs at an average rate of 57.7\%.}
These limitations highlight that constraint quality, rather than the
fuzzing algorithm itself, is often the primary bottleneck in generating
valid test inputs.
More recent techniques, such as Pathfinder~\cite{pathfinder2025} and Centaur~\cite{centaur2026}, while improving input validity on the DL domain, are still domain-specific and do not generalize beyond DL libraries.

In this paper, we propose \tname{}
(\underline{DO}cumentation-\underline{G}uided \underline{FUZZ}ing),
a documentation-guided approach that automatically extracts precise
input constraints from API documentation and uses them to
\emph{complement existing fuzzers}.
Given a target API, \tname{} leverages large language models (LLMs) to
extract input constraints directly from natural-language
documentation and translates them into a machine-readable form.
Rather than introducing a new fuzzing algorithm, \tname{} integrates
these constraints into an existing grammar-based fuzzing workflow,
thereby improving the fuzzer’s ability to generate valid inputs with
minimal manual effort.
\rev{\tname{} is designed to support APIs across application domains.
It extracts executable constraints from natural-language documentation
and integrates them into constraint-aware fuzzing, subject to the
parameter types and structures supported by its grammar.}

Concretely, \tname{} builds on \emph{Fandango}, a Python
language-based fuzzer~\cite{Zamudio2025}, which provides native support
for grammar-based input generation with constraints.
\tname{} first generates a grammar that captures the structure of
concrete API inputs and then augments this grammar with
LLM-extracted constraints.
The resulting constrained grammar is passed to Fandango, which
efficiently generates inputs that satisfy both syntactic and semantic
constraints.
Across 1,100 APIs of multiple domains,
\tname{} improves Fandango by generating 11.1\%
more valid inputs within the same time budget, while increasing the
average pass rate by 15.6 percentage points,
indicating that the constraints extracted by \tname{} are both precise and effective in guiding fuzzing towards valid inputs.
\rev{In this comparison, we also include a direct LLM baseline, in which an LLM
writes a harness that generates inputs for the API.
While the LLM baseline achieves a higher pass rate and
generates valid inputs faster,
the inputs it generates are less diverse and cover less of the valid input space:
on a sample of 101 APIs, for which we manually defined 980
narrow constraints describing distinct regions of the valid inputs, \tname{}'s inputs cover 70.7\% of these regions, against
66.3\% for Fandango and 63.2\% for the LLM baseline.
Moreover, a manual analysis of the constraints that \tname{} extracts for
these APIs shows that they have a precision of 69.3\% and a recall of
70.7\% with respect to a manually built ground truth.}

\rev{We also evaluate \tname{} on DL libraries, whose APIs impose complex
input constraints and are targeted by several specialized approaches.
We consider three complementary baselines: DocTer~\cite{docter2022},
which extracts constraints from documentation using rule-based parsing;
ACETest~\cite{acetest2023}, which extracts constraints from input
validation paths in the implementation; and Centaur~\cite{centaur2026},
which uses LLMs and execution feedback to learn constraints before fuzzing.}

\rev{Compared with DocTer, \tname{} increases the average pass rate from
46.5\% to 70.3\%, an improvement of 23.8 percentage points, generates
475 more valid inputs per API, and increases code coverage by 53 lines
and 13 branches on average.}

Compared with ACETest, which relies on code analysis to extract constraints,
our experiments show that by complementing ACETest with
\tname{}’s documentation-based constraints, we improve the pass rate by up
to \rev{11.5 percentage points} (from 57.7\% to 69.2\%), \rev{generate up to
36\% more valid inputs per second, as the constraints discard inputs
that would fail before executing them,} and boost code coverage by over
3K lines and 700 branches, demonstrating that LLM-guided constraint
extraction can significantly enhance white-box fuzzing even without
analyzing code.

\rev{
Compared with Centaur,
on 264 PyTorch and TensorFlow APIs,
\tname{} produces valid inputs for 243--252 APIs against 163 for
Centaur, and about ten times more distinct valid inputs; Centaur's inputs, validated by execution, reach
a higher pass rate (95.8\% vs.\ 78.3--81.1\% on average).
We find that Centaur's validity comes from these executions rather than from its LLM, that \tname{}'s
LLM-extracted constraints rarely exclude valid inputs, and that the two tools reach largely different
inputs and code; \tname{} also found a previously unreported bug in TensorFlow that Centaur does not
reach.}

\rev{Finally, we evaluate \tname{} on 2,048 APIs from five Python libraries.
It generates at least one valid input for 1,010 APIs (49.3\%) and
successfully generates grammars for 99.8\% of the APIs, without manual
tuning. With a fuzzing budget of 10 minutes per API, the full experiment
takes 291 hours on a single processor.
Beyond valid-input generation, \tname{} exposes crashes in 25 PyTorch
and TensorFlow APIs, including nine TensorFlow APIs.
Our fix for the most severe TensorFlow finding, a silent
uninitialized-memory disclosure, was merged upstream.}

To sum up, this paper makes the following contributions:
\begin{itemize}
  \item \tname{}, a documentation-guided approach that uses LLMs to
automatically extract input constraints from API documentation and
integrate them into grammar-based fuzzing workflows.
  \item A practical technique for complementing existing black-box and
white-box fuzzers—implemented using the Fandango language-based
fuzzer—with precise, automatically inferred constraints.

\item \rev{An evaluation of constraint quality, valid-input generation,
  and coverage against grammar-based, direct LLM, and specialized
  constraint-based approaches, together with an assessment of scalability
  and defects exposed in real libraries.}

\item \rev{A comparison with Centaur, a state-of-the-art LLM-based constraint-learning fuzzer for DL
  libraries, showing that \tname{} produces valid inputs for more APIs and far more diverse ones, that
  its constraints rarely exclude valid inputs, and that the two approaches are complementary.}

\end{itemize}

\section{Motivating Examples}
\label{sec:motivating-example}

Many widely used software libraries expose APIs with complex input
requirements that go beyond simple type checking. These requirements
often involve structured inputs, inter-parameter dependencies, and
conditional constraints that must be satisfied to exercise meaningful
program behavior. Automatically generating valid inputs for such APIs
is therefore a central challenge for automated testing.

This challenge is especially visible in deep learning (DL) libraries
such as \torch{} and \tf{}, which operate on multidimensional tensors
and impose rich semantic constraints on their inputs. However, similar
issues arise in other domains, including numerical and scientific
computing libraries.

Consider the API \CodeIn{torch.mv} from \torch{}, which computes the
matrix--vector product of a matrix and a vector.
Figure~\ref{fig:torch-mv-doc} shows its official documentation.
This API accepts two parameters:
\CodeIn{input}, which must be a two-dimensional tensor (a matrix), and
\CodeIn{vec}, which must be a one-dimensional tensor (a vector).
Moreover, the shapes of these tensors must be compatible: if
\CodeIn{input} has shape \CodeIn{(n, m)}, then \CodeIn{vec} must have
shape \CodeIn{(m)}.

These constraints span both individual parameters (dimensionality) and
relationships across parameters (shape compatibility). Generating
inputs that violate these constraints results in immediate rejection
by the API, while generating inputs that satisfy them is necessary to
exercise deeper computation paths. As DL models and operators grow more
complex, such constraints become increasingly intricate, making manual
specification and maintenance difficult.

Similar challenges arise outside the DL domain.
Consider the \CodeIn{scipy.linalg.inv} API from the SciPy library, which
computes the inverse of a matrix.
This function requires its input \CodeIn{a} to be a square matrix (or a
batch of square matrices), expressed by the shape constraint
\CodeIn{(..., M, M)}.
Beyond this basic requirement, the API introduces multiple conditional
constraints that depend on optional parameters.
For instance, the behavior of the function changes depending on the
value of the \CodeIn{assume\_a} parameter, which specifies structural
properties of the matrix (e.g., diagonal, symmetric, positive
definite).
When \CodeIn{assume\_a='pos'}, the meaning of the \CodeIn{lower}
parameter becomes relevant and determines which triangle of the matrix
is accessed, while other entries are ignored.

These constraints are not enforced by the type system and are only
partially checked at runtime. Instead, they are described informally
in natural-language documentation, often spread across parameter
descriptions and notes. Correct input generation therefore requires
reasoning about shape constraints, parameter interactions, and
conditional semantics—challenges that are comparable in complexity to
those found in DL APIs.

Across domains, documentation often serves as the primary source of
information about such constraints.
Formal specifications are rare, and existing fuzzers typically rely on
either coarse-grained input models or manually crafted constraints.
As a result, fuzzing efforts frequently waste time generating invalid
inputs that are immediately rejected, while failing to systematically
explore valid but corner-case inputs that satisfy subtle
documentation-level constraints.

These examples illustrate that the main obstacle to effective API
fuzzing is often not the lack of powerful input generators, but the
lack of precise, machine-readable constraints.
Automatically extracting such constraints from documentation—and
integrating them into existing fuzzing workflows—can substantially
improve the generation of valid inputs and the effectiveness of
automated testing.

\begin{figure}[t]
\centering
\begin{lstlisting}[language=Python]
def mv(input, vec, *, out=None) -> Tensor:
    """
    Performs a matrix-vector product of the matrix `input` and the vector `vec`.

    If `input` is a `(n x m)` tensor, `vec` is a 1-D tensor of size m, `out` will be a 1-D tensor of size n.

    - Note:
      This function does not `broadcast`.
    
    Args:
    - input (Tensor): matrix to be multiplied
    - vec (Tensor): vector to be multiplied
    
    Keyword args:
    - out (Tensor, optional): the output tensor.

    Example:
    >>> mat = torch.randn(2, 3)
    >>> vec = torch.randn(3)
    >>> torch.mv(mat, vec)
    tensor([ 1.0404, -0.6361])
    """
\end{lstlisting}
\caption{Docstring of the \CodeIn{torch.mv} API
from the PyTorch 2.2.2 library.}
\label{fig:torch-mv-doc}
\end{figure}

\subsection{Limitations of General Fuzzing Techniques}
\label{sec:limitations}

Coverage-guided fuzzers such as AFL~\cite{aflfuzz} and
libFuzzer~\cite{libfuzzer} have proven effective in many testing
scenarios. However, they are less effective for APIs that impose strict
structural and semantic constraints on their inputs. In domains such
as deep learning, numerical computing, and scientific libraries,
inputs must satisfy non-trivial requirements on shapes, dimensions,
value ranges, and inter-parameter relationships. \rev{Random mutation of serialized inputs—such as tensors or arrays—rarely
produces valid inputs; the resulting inputs are typically rejected early
by input validation checks.}
Consequently, these fuzzers fail to reach deeper execution paths and
achieve limited coverage.

Grammar-based~\cite{Godefroid2008,Hodovan2018,Holler2012} and
language-based~\cite{Steinhofel2023,Zamudio2025} fuzzers address this
issue by generating inputs from grammars augmented with semantic
constraints, thereby improving input validity. However, these
approaches fundamentally rely on manually defined grammars and
constraints. For large libraries exposing thousands of APIs—such as
\torch{}, \tf{}, or SciPy—writing and maintaining executable grammars
that accurately capture API-specific constraints is labor-intensive,
error-prone, and difficult to scale. As a result, despite their strong
input generation capabilities, these techniques remain impractical
for comprehensive testing of large, evolving API ecosystems.

These limitations motivate the need for automated approaches that can
scale across large and diverse API surfaces while capturing
documentation-level constraints with sufficient precision. We now
discuss the limitations of two representative state-of-the-art
techniques that aim to address this challenge in the context of DL
libraries.

\subsection{Limitations of DL-Specific Fuzzing Techniques}

Several recent approaches propose DL-specific fuzzing techniques that
encode domain knowledge about tensors and operators, such as
Centaur~\cite{centaur2026}, TitanFuzz~\cite{deng2023}, DeepConstr~\cite{deepconstr2024}, and
DFuzz~\cite{dfuzz2025}. These techniques improve input validity by
hard-coding operator semantics, designing specialized input
generators, or learning constraints from execution traces.
\rev{Centaur, the most recent of them, learns its constraints automatically, but by executing
the library: before fuzzing, it executes the API to decide which of the rules proposed by an LLM hold,
and our comparison (Section~\ref{sec:centaur}) shows that these executions, rather than the LLM,
produce its validity.}

While effective within their targeted scope, these approaches are
domain-specific and require substantial manual effort to encode or
maintain operator-level knowledge. Moreover, their designs are tightly
coupled to DL abstractions and do not generalize to other libraries
that expose similarly complex APIs, such as numerical or scientific
computing frameworks. In contrast, documentation-driven constraints
are available across domains and evolve naturally with APIs, making
them a more general and sustainable source of specification.

DocTer~\cite{docter2022} is a black-box fuzzing technique that extracts
input constraints from API docstrings using rule-based parsing.
DocTer first learns syntactic extraction rules from a manually
annotated set of APIs and then applies these rules to unseen APIs to
infer constraints, which are subsequently used to guide fuzzing.

While effective in some cases, DocTer’s precision is inherently limited
by the expressiveness and coverage of its rules. If a docstring
expresses constraints using linguistic patterns that were not observed
during training, DocTer fails to extract them. This brittleness is
particularly problematic for constraints involving relationships
between parameters or conditional semantics.

For example, for the \CodeIn{torch.mv} API, DocTer extracts only a
single constraint:
{\small
\begin{verbatim}
ndim(vec) == 1
\end{verbatim}
}
It fails to infer that \CodeIn{input} must be a two-dimensional tensor
and that the size of \CodeIn{vec} must match the second dimension of
\CodeIn{input}. As a result, most generated inputs violate the API’s
implicit assumptions and are rejected during execution. In practice,
using DocTer’s constraints to generate 2,000 inputs for
\CodeIn{torch.mv} produces only \emph{51} valid inputs, illustrating
how incomplete constraint extraction severely limits fuzzing
effectiveness.

ACETest~\cite{acetest2023} adopts an orthogonal, white-box approach by
extracting constraints from input validation code paths. By observing
runtime checks that lead to exceptions or errors, ACETest infers
constraints and synthesizes input generators accordingly.

This approach, however, is inherently coverage-dependent: ACETest can
only infer constraints from validation paths that are actually
executed. If initial test inputs fail to reach certain checks, the
corresponding constraints remain undiscovered. This limitation is
particularly severe for APIs whose validation logic depends on
non-trivial input relationships that are unlikely to be satisfied by
default inputs.

For instance, when tasked with generating 2,000 inputs for
\CodeIn{torch.mv}, ACETest fails to produce a single valid input,
because it does not observe the relevant shape compatibility checks.
This highlights that white-box constraint extraction alone is
insufficient when access to informative execution paths depends on
already satisfying undocumented or implicit constraints.

Across black-box, white-box, and domain-specific fuzzing techniques,
the primary bottleneck remains the availability of precise,
machine-readable input constraints. Existing approaches either extract
constraints incompletely, depend on fragile execution coverage, or
require substantial manual effort. These limitations motivate an
approach that automatically extracts rich constraints from natural-
language documentation and integrates them into existing fuzzing
workflows to improve input validity and scalability.

\section{DoGFuzz: Our Documentation-guided and Language-based
  Fuzzing}

\begin{figure}[t]
  \centering
  \includegraphics[width=\textwidth]{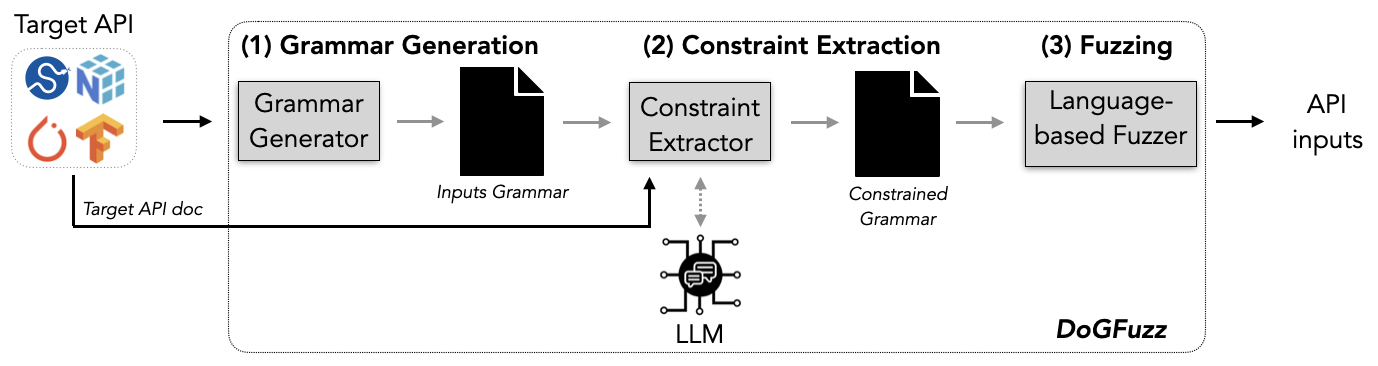}
  \caption{Overview of \tname{}.}
  \label{fig:overview}
\end{figure}

\tname{} addresses the limitations of prior work by automatically
extracting input constraints from natural-language API documentation
and using them to guide \emph{constraint-aware} input generation.
Rather than proposing a new fuzzing algorithm, \tname{} complements an
existing language-based fuzzer with automatically inferred constraints,
thereby eliminating the need for handcrafted specifications while
improving input validity and coverage.

At a high level, \tname{} combines the broad applicability of
documentation-based approaches (e.g., DocTer) with the precision of
language-based fuzzing. Given a target API, \tname{} prompts a large
language model (LLM) using a few-shot input/output format to (i)
identify constraints stated in the API docstring and (ii) encode them
as \emph{Python boolean expressions}. This representation is expressive
enough to capture inter-parameter relationships and conditional logic,
while remaining directly executable during input generation.

For the motivating example \CodeIn{torch.mv}, \tname{} extracts the
following constraints:
{\small
\begin{verbatim}
ndim(vec) == 1
ndim(input) == 2
ith_dim(input, 1) == ith_dim(vec, 0)
\end{verbatim}
}
The first two constraints capture per-parameter requirements
(dimensionality), while the last constraint captures an inter-parameter
relationship (shape compatibility).

Once extracted, \tname{} incorporates these constraints into a
constraint-aware grammar and relies on \emph{Fandango}~\cite{Zamudio2025,fandango-tool},
a Python language-based fuzzer that supports grammars annotated with
semantic constraints (as executable \CodeIn{where} clauses). Fandango
then generates inputs that are both syntactically well-formed and
semantically valid with respect to the extracted constraints.

This combination yields a fuzzing process that is both
\emph{precise}—because constraints are enforced during generation—and
\emph{efficient}—because it avoids spending most executions on inputs
that fail early validation. For example, when asked to generate 2,000
inputs for \CodeIn{torch.mv}, \tname{} produces 2,000 valid inputs,
whereas DocTer produces 51 and ACETest produces none in the same task,
illustrating how constraint precision directly impacts fuzzing
effectiveness.

The remainder of this section details the three steps of \tname{}
depicted in Figure~\ref{fig:overview}:
(1) generating an input grammar from the API signature,
(2) extracting and validating constraints from the API's docstring using an
LLM, and (3) fuzzing using Fandango on the resulting constrained
grammar.

\subsection{Inputs Grammar Generation}
\label{sec:grammar-generation}

\setlength{\grammarparsep}{0.1cm}
\setlength{\grammarindent}{1cm}

\begin{figure}[t]
\begin{center}
\begin{flushleft}
\textcolor{gray}{\itshape // API-specific rules: start rule and rules for each parameter}
\end{flushleft}
\begin{grammar}
<start> ::= `{' <tensor_arg> `,' <int_arg> `,' ... `}'

<tensor_arg> ::= `"tensor_arg":{"shape":[' <shape> `],"dtype":"' <dtype> `"}'

<int_arg> ::= `"int_arg":' <int>

<float_arg> ::= `"float_arg":' <float>

<bool_arg> ::= `"bool_arg":' <bool>
\end{grammar}
\vspace{0.3cm}
\begin{flushleft}
\textcolor{gray}{\itshape // Base rules: rules for generating values of supported types}
\end{flushleft}
\begin{grammar}
<shape> ::= <shape_value> | <shape_value> `,' <shape>

<shape_value> ::= <int>

<dtype> ::= `int32' | `int64' | `float32' ...

<int> ::= r'[0-9]' | r'[1-9]' <digit>+

<float> ::= <int> `.' <digits>

<digits> ::= <digit>+

<bool> ::= `true' | `false'
\end{grammar}
\end{center}
\caption{Generic illustration of grammars generated by \tname{}.
API-specific rules are derived from the parameters of the target API,
while base rules generate values of supported types.}
\label{generic-grammar}
\end{figure}

The first step of \tname{} generates a grammar for a target API $A$.
This grammar, denoted $G_A$, defines the language
$\mathcal{L}(G_A)$ of concrete input values accepted by the API.
Elements of $\mathcal{L}(G_A)$ are JSON objects representing API
inputs, where keys correspond to parameter names and values represent
concrete parameter values.

Figure~\ref{generic-grammar} shows a generic grammar for a hypothetical
API \CodeIn{A(tensor\_arg, int\_arg, float\_arg, bool\_arg)}.
Grammar generation proceeds in two phases.
First, \tname{} initializes a set of \emph{base rules} that generate
concrete values for supported parameter types (rules
\nonterm{shape}--\nonterm{bool} in the figure).
For tensor parameters, the \nonterm{shape} rule generates a list of
integers representing tensor dimensions, while \nonterm{dtype}
specifies the tensor data type.
Additional base rules generate values for primitive types such as
\CodeIn{int}, \CodeIn{float}, and \CodeIn{bool}.
We also support \CodeIn{str} and \CodeIn{list} types, omitted from the
figure for brevity.

Second, \tname{} derives \emph{API-specific rules} from the target
API’s signature.
For each parameter, it creates a grammar rule that maps the parameter
name to its corresponding value type.
\rev{As Python signatures rarely carry type information, \tname{} loads the parameter names and types of each API from a one-time configuration file, as it is typically done in related approaches, which also rely on a per-API description of the parameters~\cite{docter2022,acetest2023}.}
Tensor parameters are represented as JSON objects containing both
shape and dtype, while non-tensor parameters are represented by values
of their respective types.
Finally, a \nonterm{start} rule combines all parameters into a single
JSON object representing a complete API invocation.

For example, for the \CodeIn{torch.mv} API (Section~\ref{sec:motivating-example}),
\tname{} generates the following API-specific rules:
\begin{small}
\begin{grammar}
<start> ::= `{'<input>`,'<vec>`}'

<input> ::= `"input":{"shape":['<shape>`], "dtype":"' <dtype> `"}'

<vec> ::= `"vec":{"shape":['<shape>`], "dtype":"' <dtype> `"}'
\end{grammar}
\end{small}

These rules allow the grammar to generate JSON inputs such as:
{\small
\begin{verbatim}
{"input":{"shape":[2,3],"dtype":"float32"}, "vec":{"shape":[3],"dtype":"float32"}}
\end{verbatim}
}

During fuzzing, \tname{} generates such JSON objects and automatically
translates them into concrete Python objects passed to the target API.
We use a JSON-based representation because it provides a uniform and
easily parsable encoding for structured inputs, simplifying both
constraint integration and input materialization.

\subsection{Constraint Extraction}
\label{sec:constraint-extraction}

\rev{The grammar generated in the first step captures the structure of API
inputs. The second step uses an LLM to extract constraints from the API's
docstring and incorporates them into the grammar to guide
constraint-aware fuzzing.}

\subsubsection{LLM-based Constraint Extraction}

\begin{figure}[t]
\centering
\small
\begin{tabular}{|p{0.9\textwidth}|}
\hline
\cellcolor{gray!20}
You are a constraint extractor. Given the documentation of a Python library API, such as a Pytorch API or a TensorFlow API, your goal is to extract the constraints of the API inputs.
\hfill\circnum{1}
\\
\hline
\cellcolor{blue!15}
Your output must satisfy the following: \newline
- Must be a list of all the constraints you identified \newline
- Each constraint must be expressed as a Python logical condition (e.g., `dim == 0', `l > 0') \newline
- Related numeric constraints must be expressed as a single condition (e.g., `l > 0 and l < 5') \newline
- You are allowed to use any Python built-in function in the constraints (e.g., abs(i) <= 1) \newline
- You are allowed to use any Python logical operator in the constraints (e.g., 'and', 'or', 'not'), but YOU CANNOT use if-else statements \newline
- If you identify an implication constraint, i.e., a implies b, express it as `not a or b' \newline
- For arguments of tensor type, you can use these helper functions in the constraints: \newline
\hphantom{xxx} \{helper_functions_list\} \newline
\newline
Please, ensure the following: \newline
- DO NOT use any other function or access any object field, you only can use the built-in functions or the helper functions \newline
- DO NOT write anything (explanation or context) after the constraints, just produce the list of constraints as output \newline
- DO NOT use any brackets, items, or special formatting, just produce the output in the same format as the examples below.
\hfill\circnum{2} \\
\hline
\cellcolor{green!20}
Here are some input/output examples: \newline
INPUT: \newline
\hphantom{xxx}\{example1\_doc\} \newline
OUTPUT: \newline
\hphantom{xxx}\{example1\_constraints\} \newline
...
\hfill\circnum{3}
\\
\hline
\hphantom{xxx} \newline
\hphantom{xxx}\{api\_doc\}
\hfill\circnum{4} \\
\hline
\end{tabular}
\caption{\rev{Prompt template used by \tname{} to extract constraints from the documentation of a given API.}}
\label{fig:prompt-template}
\end{figure}

Given a target API $A$ and its docstring $D$
(obtained via \CodeIn{A.__doc__}),
\rev{\tname{} uses an LLM to extract parameter constraints from $D$.}
Figure~\ref{fig:prompt-template} shows the prompt template.

The prompt consists of a system prompt and a user prompt.
The system prompt includes:
(i) a role definition instructing the LLM to act as a constraint
extractor,
(ii) detailed instructions specifying that constraints must be
expressed as Python boolean expressions,
and (iii) a small set of input--output examples following a few-shot
prompting strategy.
The user prompt contains only the docstring $D$ of the target API.

Constraints are expressed as Python logical conditions, allowing the
use of built-in functions and logical operators (e.g.,
\CodeIn{and}, \CodeIn{or}), but disallowing control-flow constructs.
Implication constraints are encoded as logical disjunctions
(\CodeIn{not a or b}).

To facilitate concise and reliable constraint expression, \tname{}
provides a set of domain-specific helper functions:
\begin{itemize}
\item \CodeIn{num_d(t)}: number of tensor dimensions;
\item \CodeIn{ith_dim(t,i)}: size of the $i$-th dimension;
\item \CodeIn{dtype_in(t,S)}: membership of tensor dtype in set $S$;
\item \CodeIn{same_dtype(t1,t2)}: dtype equality;
\item \CodeIn{same_shapes(t1,t2)}: shape equality;
\item \CodeIn{are_broadcastable(t1,t2)}: broadcast compatibility.
\end{itemize}

These helpers capture properties frequently described in API
documentation.
\rev{These helper functions are optional, but help reduce the risk of
hallucinated or overly complex constraints.}

In our experiments, we use two \sota{} LLMs:
\CodeIn{Mistral Large 2}~\cite{mistral-large-llm} and
\CodeIn{GPT-4.1}~\cite{gpt-4-1}, accessed via their respective APIs.

\subsubsection{Constraint Filtering}

LLM-generated constraints may contain syntax errors or references to
undefined functions or variables.
To prevent invalid constraints from reaching the fuzzer, \tname{}
post-processes all extracted constraints.
Each constraint is first parsed using \CodeIn{ast.parse}; constraints
that raise parsing errors are discarded.
For syntactically valid constraints, \tname{} additionally checks that
all variables refer to API parameters and all function calls refer to
known helper functions.
Constraints failing these checks are excluded.

\subsubsection{Grammar Extension}

\begin{table}[t]
  \caption{LLM-generated constraints for the \CodeIn{torch.mv} example and their corresponding grammar constraints.}
  \label{fig:constraints-to-grammar}
  \small
  \centering
  \begin{tabular}{l|l}
    \toprule
    \textbf{LLM-Generated Constraints} & \textbf{Grammar Constraints} \\
    \midrule
    \verb|ndim(vec) == 1| & \verb|where ndim(str(<vec>)) == 1| \\

    \verb|ndim(input) == 2| & \verb|where ndim(str(<input>)) == 2| \\

    \verb|ith_dim(input, 1) == ith_dim(vec, 0)| & \verb|where ith_dim(str(<input>), 1) == ith_dim(str(<vec>), 0)| \\
    \bottomrule
  \end{tabular}

\end{table}

Constraints that pass filtering are incorporated into the grammar
generated in Section~\ref{sec:grammar-generation}.
\rev{\fan~\cite{Zamudio2025} expresses these constraints as \CodeIn{where}
clauses over grammar rules.}

\rev{Since constraints that pass filtering are expressed over API parameters
and each parameter corresponds to a grammar rule,} \tname{} translates each
constraint by replacing parameter names with the corresponding grammar
non-terminals.
For example, the constraint \CodeIn{ndim(vec) == 1} is translated to
\CodeIn{where ndim(str(<vec>)) == 1}, where \CodeIn{str} returns the
string representation of the value generated for \nonterm{vec}.

Table~\ref{fig:constraints-to-grammar} illustrates this translation for
the \CodeIn{torch.mv} example.
The resulting constrained grammar is then passed to the final fuzzing
step.

\subsection{Constraint-aware Fuzzing}

\rev{In the final step, \tname{} passes the constrained grammar to \fan{}
to generate inputs that conform to the grammar and satisfy the extracted
Python logical conditions.}

This capability is essential for APIs with complex input requirements,
such as deep learning and numerical libraries, where validity depends
on properties like tensor dimensionality, shape compatibility, value
ranges, and inter-parameter dependencies.
By enforcing constraints during generation, \fan{} avoids the
inefficiency of traditional mutation-based fuzzing, which typically
produces a large fraction of invalid inputs that are rejected early.

\rev{\textbf{Input materialization.}
Each input generated by \fan{} is a JSON string, which \tname{} parses and
converts into Python objects.
For a tensor parameter, \tname{} maps the generated \CodeIn{dtype} to the
corresponding dtype object of the library (\eg{} \CodeIn{"float32"} to
\CodeIn{torch.float32}) and creates a tensor of the generated \CodeIn{shape}
filled with random values;
lists of tensors are built in the same way from a list of shapes.
Scalar values are converted with \CodeIn{int}, \CodeIn{float} and
\CodeIn{bool}, and strings, dtype names and lists of numbers are passed
unchanged.
For instance, the \CodeIn{torch.mv} input}
{\color{revision}\small
\begin{verbatim}
{"input":{"shape":[2,3],"dtype":"float32"}, "vec":{"shape":[3],"dtype":"float32"}}
\end{verbatim}
}
\rev{\noindent is materialized as}
{\color{revision}\small
\begin{verbatim}
torch.mv(input=torch.randn([2,3], dtype=torch.float32),
         vec=torch.randn([3], dtype=torch.float32))
\end{verbatim}
}
\rev{\noindent \tname{} invokes the API with keyword arguments, falling back to positional
arguments when the API does not accept keywords.}
During execution, \tname{} monitors crashes, uncaught exceptions, and
other unexpected behaviors that may indicate robustness issues or
unhandled edge cases.

To generate constraint-satisfying inputs, \fan{} employs an
evolutionary search process with tunable hyperparameters, including
population size, number of generations, and crossover and mutation
rates.
We calibrated these parameters by analyzing \fan{}’s efficiency in
satisfying constraints across a representative set of APIs.
Details of the experimental setup %
are reported in Section~\ref{sec:evaluation}.

\subsection{Implementation}

We implement \tname{} as a Python tool that, given a target API,
automatically generates a constrained grammar and uses \fan{} to
produce valid test inputs.
During grammar generation, \tname{} retrieves the API’s documentation
\rev{via the \CodeIn{__doc__} attribute and invokes an LLM to extract input
constraints.}
In our implementation, we use the OpenAI API~\cite{openai-api} and the
Mistral API~\cite{mistral-api} for constraint extraction.

For constraint-aware fuzzing, \tname{} uses \fan{} version~0.1.7
\cite{fandango-tool}.
The full implementation, along with all datasets, scripts, and
experimental artifacts used in our evaluation, is publicly available
in our replication package~\cite{dogfuzz-site}.

\section{Evaluation}
\label{sec:evaluation}

We evaluate \tname{} by addressing the following research questions:

\begin{description}

\item[\textbf{RQ1}] \emph{How does \tname{} compare with plain grammar-based fuzzing and with direct LLM-based input generation?}
\rev{This question evaluates how \tname{} improves over its two main
components when used on their own.
We compare \tname{} against \fan{}~\cite{Zamudio2025}, a
state-of-the-art language-based fuzzer without constraints, and
against a direct LLM baseline that produces a harness generating
inputs from the API documentation.
Our hypothesis is that extracting constraints from documentation and using them to guide fuzzing
improves input validity and valid input throughput over plain grammar-based fuzzing,
and produces more diverse inputs than generating them directly with the LLM.}

\item[\textbf{RQ2}] \rev{\emph{How precise is \tname{} in extracting constraints from API documentation?}
This question assesses the constraints themselves, independently of the fuzzing results.
For a sample of 101 APIs, we manually build the ground truth
constraints stated in the documentation and compare them with the constraints extracted by
\tname{}, measuring precision (the proportion of extracted constraints that are correct) and
recall (the proportion of ground truth constraints captured by the extracted ones).
Our hypothesis is that most of the constraints extracted by \tname{} are correct, capturing most of the constraints stated in the documentation.}

\item[\textbf{RQ3}] \rev{\emph{How does \tname{} compare with state-of-the-art constraint-based API testing approaches?}
We compare \tname{} with three specialized approaches for DL libraries:
DocTer~\cite{docter2022}, ACETest~\cite{acetest2023}, and Centaur~\cite{centaur2026}.
The DocTer comparison assesses whether LLM-based constraint extraction improves
valid-input generation and coverage over rule-based extraction from documentation.
The ACETest comparison assesses whether documentation-derived constraints complement
constraints extracted from implementation, distinguishing the effect of filtering
from improvements in input generation.
The Centaur comparison assesses the tradeoffs between documentation-only constraint
extraction and LLM-based constraint learning with execution feedback, examining
validity, semantic diversity, over-restriction, coverage, and cost.}

\item[\textbf{RQ4}] \rev{\emph{How scalable is \tname{} across large API surfaces, and can it identify real issues?}
This question evaluates \tname{}'s scalability and its ability to expose
defects in real libraries.
We analyze its end-to-end performance—including constraint extraction,
grammar generation, and fuzzing—on 2,048 APIs from five Python libraries:
\ulib{}, \sci{}, \np{}, \torch{}, and \tf{}.
We also investigate abnormal terminations, reproduce native-code failures,
and check whether the findings persist in newer library versions.}

\end{description}

\subsection{Subjects and Experimental Setup}

\subsubsection{Subjects.}

To evaluate scalability, we consider \rev{2,048 APIs} from five widely
used Python libraries spanning different domains:
\ulib{}~3.12 (networking),
\sci{}~1.17.0 (scientific computing),
\np{}~1.26.4 (numerical computing),
\torch{}~2.2.2, and
\tf{}~2.16.2 (deep learning).
\rev{The \torch{} and \tf{} APIs are drawn from those analyzed in
DocTer~\cite{docter2022} and ACETest~\cite{acetest2023}.}
For \sci{}, we consider functions in the \texttt{scipy.linalg} submodule.
For \np{}, we consider functions in most of the submodules,
including routines for array creation and manipulation, binary operations,
datetime support, linear algebra, logic functions and mathematical functions.
For \ulib{}, we only consider the \texttt{urllib.parse} submodule.
In the case of \sci{}, \np{} and \ulib{}, we started with all APIs in the mentioned submodules, and later discarded those
involving unsupported parameter types.

In RQ1, for a fair comparison, we select 1,100 APIs (among the 2,048) for which
\fan{} and \tname{} successfully
performed the fuzzing process within a 10-minute time budget.
While in principle both tools can be applied to the same APIs, in practice
some APIs cause failures during fuzzing due to different reasons.
While both tools can fail due to the generation of very large objects
(e.g., arrays or tensors),
\tname{} may also fail when unsatisfiable constraints are extracted
by the LLM or when the LLM fails to extract any constraint.
These failure reasons are analyzed in RQ4.

\rev{For the ground truth coverage analysis of RQ1, we use a subset of
101 of the 1,100 APIs (30 from \torch{}, 25 from \tf{}, 20 from \np{}, 15
from \sci{} and 11 from \ulib{}), for which we manually build the
ground truth constraints and the narrow constraints described in the
RQ1 setup.
The same 101 APIs are used in RQ2 to assess the precision and recall of
the extracted constraints.}

For RQ3, we analyze 302 APIs in total:
152 from \torch{} and 150 from \tf{}.
This selection follows the evaluation setup of
ACETest~\cite{acetest2023} and includes only
APIs for which DocTer constraints are available.

Finally, for RQ4, we evaluate \tname{} on the full set of 2,048 APIs to analyze its scalability and failure modes across a large and diverse set of APIs.

\subsubsection{RQ1 Setup.}

To answer RQ1, we fuzz each selected API for 10 minutes using \rev{three}
approaches:
\begin{itemize}[leftmargin=*]
\item \textbf{\fan{}}: the baseline language-based fuzzer without
  constraint guidance.
\rev{\item \textbf{LLM(M)}: a direct LLM baseline, in which
  the \CodeIn{Mistral} LLM receives the same information as \tname{} (the API
  name, its arguments with their types, and its documentation) and is
  asked to write an input generator for the API, i.e., a Python
  function that returns a new random input on each call.
  We then repeatedly call the generator and execute the API on the produced inputs.
  We allow it to generate as many inputs as the approach (\fan{} or \tname{}(M)) that executed more inputs for that API, up to a maximum of 10 minutes.}
\item \textbf{\tname{}(M)}: \tname{} using the \CodeIn{Mistral} LLM for
  constraint extraction, with temperature set to 0.7 and a maximum of
  1K tokens.
  Extracted constraints are embedded in the grammar passed
to \fan{}.
Since \fan{} employs an evolutionary search process, it exposes
hyperparameters such as population size, number of generations, and
crossover and mutation rates.
We calibrated these parameters by analyzing \fan{}’s ability to find
constraint-satisfying inputs across 114 APIs.
The resulting values are used consistently in all experiments.
\end{itemize}

To evaluate RQ1, we use the following metrics:
\begin{itemize}[leftmargin=*]
  \item \textbf{Valid Inputs}: number $v$ of inputs satisfying all API
  validity checks.
  \item \textbf{Pass Rate}: ratio of valid inputs, $v$ divided by the
  total number of generated inputs.
  \item \textbf{Time}: total time $s$ (in seconds) spent generating
  inputs.
  \item \textbf{Valid Inputs/s}: valid input throughput, computed as
  $v / s$.
\rev{\item \textbf{Ground Truth Coverage}: the proportion of the valid
  input space explored by the valid inputs.}
\end{itemize}

\rev{Note that the valid inputs, pass rate and valid inputs/s metrics measure how
many valid inputs are generated, but not how diverse they are
(e.g., a tool may generate many valid inputs that always exercise the same tensor rank or data type).
The intent of the ground truth coverage metric is to measure how diverse the valid inputs are. For this,
we manually build, for a sample of 101 APIs
a set of \emph{narrow constraints} that
partition the valid input space of each API into regions.
The sample is drawn from the RQ1 APIs with documentation, with a
fixed number of APIs per library (30 from \torch{}, 25 from \tf{}, 20
from \np{}, 15 from \sci{} and 11 from \ulib{}) so that small libraries
are represented.
Within each library, we include all the APIs for which \tname{}(M)
achieves a lower pass rate than \fan{} (by more than 5 percentage
points), as they likely have wrong or over-restrictive constraints, and
we randomly select the rest, stratified by the difference in pass rate
with \fan{} (better or similar) and by the number of constraints
extracted by \tname{} (0, 1--2, or 3 or more).
Narrow constraints are derived from the ground truth constraints of
the API, by splitting each of them into the cases it allows (e.g., the ground truth constraint ``\CodeIn{weight} is 1-D or 2-D'' leads to the narrow constraints ``\CodeIn{weight} is 1-D'' and ``\CodeIn{weight} is 2-D''),
and from relevant characteristics of
the inputs, such as data types, ranks and sizes.
In total, we define 980 narrow constraints.
A narrow constraint is \emph{covered} by an approach if at least one input generated by the approach satisfies it.}

\subsubsection{RQ2 Setup.}
\rev{To answer RQ2, we manually analyze constraints extracted by
\tname{}(M) for the 101 sampled APIs used in the ground truth coverage analysis of RQ1.
For each API, we first build its \emph{ground truth}: we read the API
documentation and write down, in natural language, every input
constraint it states, such as ranks and shapes of tensors (\eg{}
``\CodeIn{x} is 1-D or 2-D''), relations between arguments (\eg{} ``if
\CodeIn{y} is present, it has the same shape as \CodeIn{x}''), allowed
data types, and ranges of values.
Then, for each API, we compare the ground truth with the constraints extracted by
\tname{}(M) and label each extracted constraint as \emph{correct}, if
it holds for every input that the documentation allows, or
\emph{incorrect} otherwise (\eg{} over-restrictive constraints that
exclude inputs the documentation allows, or constraints that the
documentation does not support).
Similarly, we label each ground truth constraint as \emph{covered} if
it is expressed by the extracted constraints of the API, either by a
single constraint or by several of them together.

We evaluate RQ2 using the following metrics:
\begin{itemize}[leftmargin=*]
  \item \textbf{Precision}: the number of correct extracted constraints
  divided by the number of extracted constraints.
  \item \textbf{Recall}: the number of covered ground truth constraints
  divided by the number of ground truth constraints.
\end{itemize}
We compute both metrics on the constraints used by \tname{} for
fuzzing, \ie{} the constraints that pass the filtering step
(Section~\ref{sec:constraint-extraction}).}

\subsubsection{RQ3 Setup.}

We first compare \tname{} with DocTer~\cite{docter2022}.
For each target API, we generate 2K inputs using three approaches:
\begin{itemize}[leftmargin=*]
\item \textbf{DocTer}: documentation-based black-box baseline.
  For a fair comparison, we reuse \fan{} to generate inputs satisfying
  DocTer-extracted constraints.
  We convert DocTer’s YAML-formatted constraints into Python
  expressions and embed them into the same base grammar used by
  \tname{}.
\item \textbf{\tname{}(M)}: \tname{} using the \CodeIn{Mistral} LLM with
  the same configuration as in RQ1.
\item \textbf{\tname{}(G)}: \tname{} using the \CodeIn{GPT-4.1} LLM,
  with identical temperature and token limits.
\end{itemize}

We then extend the comparison to ACETest~\cite{acetest2023}, evaluating
four configurations:
\textbf{ACETest} (original),
\textbf{ACETest+DocTer},
\textbf{ACETest+\tname{}(M)}, and
\textbf{ACETest+\tname{}(G)}.
To support documentation-based constraints, we extend ACETest to
filter generated inputs by checking whether they satisfy constraints
extracted by DocTer or \tname{} prior to API execution.
Inputs violating documentation-based constraints are discarded.
For all configurations, ACETest is instructed to generate 2K inputs
per API, following its original evaluation protocol.

For RQ3, we use the same metrics as RQ1 and additionally measure
\textbf{Coverage}, reported as the number of executed lines and
branches.
\rev{The Centaur comparison additionally examines semantic input
  diversity, over-restriction, and preparation cost; its subjects,
  configuration, and protocol are detailed in
  Section~\ref{sec:centaur}.}

\subsubsection{RQ4 Setup.}
To answer RQ4, we evaluate the scalability of \tname{}(M) on 2,048 APIs
from \ulib{}, \sci{}, \np{}, \torch{}, and \tf{}.
We analyze the proportion of APIs successfully fuzzed, the ability to
generate valid inputs, and the failure modes that prevent successful
fuzzing.

All experiments are conducted on a workstation equipped with an Intel
Xeon Gold 6154 CPU (3\,GHz), 128\,GB of RAM, running Debian/GNU Linux
11. Detailed instructions and artifacts required to reproduce our
experiments are available in our replication
package~\cite{dogfuzz-site}.

\subsection{RQ1: Comparison with Fandango and Direct LLM Input Generation}

\begin{table}
  \footnotesize
  \centering
  \setlength{\tabcolsep}{4pt}
  \caption{\label{tab:vs-baselines-summary} Performance achieved when
    fuzzing inputs during 10 minutes for 1,100 APIs. We compare
    \tname{} using \CodeIn{Mistral} (\tname{}(M)) with two baselines: (i) \fan{}, a state-of-the-art grammar-based fuzzer, and (ii) LLM(M), a direct LLM baseline that uses the \CodeIn{Mistral} LLM to
    generate an input generator for each API.
    Reported values are averages across all APIs.
    \rev{For the ground truth coverage, we report the percentage of the \#NC narrow constraints, over the sampled APIs,
    covered by at least $k$ valid inputs.}}
  \renewcommand{\arraystretch}{1.1}
  \begin{tabular}{lrlrrrrrrrrr}
    \toprule
    \multirow{2}{*}{\textbf{Library}} &
    \multirow{2}{*}{\textbf{APIs}} &
    \multirow{2}{*}{\textbf{Approach}} & \multicolumn{2}{c}{\textbf{Inputs Quality}} & \multicolumn{2}{c}{\textbf{Efficiency}} &
    \multicolumn{5}{c}{\rev{\textbf{Ground Truth Coverage}}} \\
    \cmidrule(r){4-5}
    \cmidrule(r){6-7}
    \cmidrule(r){8-12}
              & & & \textbf{Valid} & \textbf{Pass Rate} & \textbf{Time} & \textbf{Valid/s} &
              \rev{\textbf{APIs}} & \rev{\textbf{\#NC}} & \rev{\textbf{$k=1$}} & \rev{\textbf{$k=50$}} & \rev{\textbf{$k=100$}}
    \\
    \midrule
    Urllib & 11 & \fan{} & 915,146.09 & 98.91\% & 600.72s & 1,523.50\tikzmark{gtcTop} & \rev{11} & \rev{95} & \rev{61.05\%} & \rev{61.05\%} & \rev{61.05\%} \\
    & & LLM(M) & 922,326.82 & 99.33\% & 74.26s & 15,227.57 & & & \rev{77.89\%} & \rev{75.79\%} & \rev{75.79\%} \\
     &  & \cellcolor{gray!15}\tname{}(M) & \cellcolor{gray!15}845,963.64 & \cellcolor{gray!15}98.95\% & \cellcolor{gray!15}603.47s & \cellcolor{gray!15}1,402.25 & \cellcolor{gray!15} & \cellcolor{gray!15} & \cellcolor{gray!15}\rev{61.05\%} & \cellcolor{gray!15}\rev{61.05\%} & \cellcolor{gray!15}\rev{61.05\%} \\
    \cmidrule{1-12}
    Scipy & 59 & \fan{} & 5,044.81 & 21.14\% & 770.55s & 7.17 & \rev{15} & \rev{119} & \rev{74.79\%} & \rev{49.58\%} & \rev{42.02\%} \\
    & & LLM(M) & 25,487.85 & 75.59\% & 425.07s & 183.25 & & & \rev{73.95\%} & \rev{64.71\%} & \rev{61.34\%} \\
     &  & \cellcolor{gray!15}\tname{}(M) & \cellcolor{gray!15}7,085.63 & \cellcolor{gray!15}75.37\% & \cellcolor{gray!15}1,226.33s & \cellcolor{gray!15}11.44 & \cellcolor{gray!15} & \cellcolor{gray!15} & \cellcolor{gray!15}\rev{\textbf{76.47\%}} & \cellcolor{gray!15}\rev{\textbf{67.23\%}} & \cellcolor{gray!15}\rev{60.50\%} \\
    \cmidrule{1-12}
    Numpy & 171 & \fan{} & 42,679.27 & 54.30\% & 649.66s & 68.62 & \rev{20} & \rev{136} & \rev{85.29\%} & \rev{75.74\%} & \rev{75.74\%} \\
    & & LLM(M) & 64,424.92 & 74.56\% & 80.52s & 4,225.70 & & & \rev{68.38\%} & \rev{66.18\%} & \rev{66.18\%} \\
     &  & \cellcolor{gray!15}\tname{}(M) & \cellcolor{gray!15}46,427.80 & \cellcolor{gray!15}78.55\% & \cellcolor{gray!15}645.81s & \cellcolor{gray!15}74.38 & \cellcolor{gray!15} & \cellcolor{gray!15} & \cellcolor{gray!15}\rev{83.82\%} & \cellcolor{gray!15}\rev{\textbf{83.09\%}} & \cellcolor{gray!15}\rev{\textbf{83.09\%}} \\
    \cmidrule{1-12}
    \torch{} & 539 & \fan{} & 18,023.55 & 29.97\% & 762.29s & 28.85 & \rev{30} & \rev{371} & \rev{70.62\%} & \rev{52.56\%} & \rev{49.33\%} \\
    & & LLM(M) & 24,894.75 & 64.83\% & 314.34s & 1,242.07 & & & \rev{59.57\%} & \rev{58.49\%} & \rev{58.22\%} \\
     &  & \cellcolor{gray!15}\tname{}(M) & \cellcolor{gray!15}24,559.72 & \cellcolor{gray!15}41.29\% & \cellcolor{gray!15}676.90s & \cellcolor{gray!15}39.93 & \cellcolor{gray!15} & \cellcolor{gray!15} & \cellcolor{gray!15}\rev{70.62\%} & \cellcolor{gray!15}\rev{\textbf{66.58\%}} & \cellcolor{gray!15}\rev{\textbf{65.77\%}} \\
    \cmidrule{1-12}
    \tf{} & 320 & \fan{} & 20,089.51 & 13.31\% & 616.02s & 33.23 & \rev{25} & \rev{259} & \rev{48.26\%} & \rev{42.47\%} & \rev{40.15\%} \\
    & & LLM(M) & 39,073.07 & 51.69\% & 199.27s & 427.01 & & & \rev{55.21\%} & \rev{53.28\%} & \rev{52.12\%} \\
     &  & \cellcolor{gray!15}\tname{}(M) & \cellcolor{gray!15}20,882.97 & \cellcolor{gray!15}25.19\% & \cellcolor{gray!15}672.51s & \cellcolor{gray!15}34.23 & \cellcolor{gray!15} & \cellcolor{gray!15} & \cellcolor{gray!15}\rev{\textbf{64.86\%}} & \cellcolor{gray!15}\rev{\textbf{55.98\%}} & \cellcolor{gray!15}\rev{\textbf{54.44\%}} \\
    \cmidrule{1-12}
    All APIs & 1,100 & \fan{} & 30,732.49 & 29.12\% & 701.06s & 50.09 & \rev{101} & \rev{980} & \rev{66.33\%} & \rev{53.57\%} & \rev{50.82\%} \\
    & & LLM(M) & 44,170.63 & 63.44\% & 248.05s & 1,551.85 & & & \rev{63.16\%} & \rev{60.61\%} & \rev{59.80\%} \\
     &  & \cellcolor{gray!15}\tname{}(M) & \cellcolor{gray!15}34,166.40 & \cellcolor{gray!15}44.81\% & \cellcolor{gray!15}699.52s & \cellcolor{gray!15}55.72\tikzmark{gtcBot} & \cellcolor{gray!15} & \cellcolor{gray!15} & \cellcolor{gray!15}\rev{\textbf{70.71\%}} & \cellcolor{gray!15}\rev{\textbf{65.61\%}} & \cellcolor{gray!15}\rev{\textbf{64.08\%}} \\
    \bottomrule
  \end{tabular}
  \begin{tikzpicture}[remember picture, overlay]
    \draw[dashed, line width=0.1pt] ([xshift=\tabcolsep, yshift=2.3ex]pic cs:gtcTop) --
      ([xshift=\tabcolsep, yshift=-1ex]pic cs:gtcBot);
  \end{tikzpicture}
\end{table}

Table~\ref{tab:vs-baselines-summary} summarizes the results obtained by
\tname{}(M)\rev{, \fan{} and LLM(M)} when fuzzing 1,100 APIs.
The table reports, for each library, the average number of valid inputs
generated, the pass rate, the time spent generating inputs, and the
number of valid inputs generated per second.
Although each run is capped at 10 minutes, the reported execution time
may slightly exceed this limit due to API execution overhead.
\rev{LLM(M) runs are usually shorter, since they stop once they execute
as many inputs as \fan{} or \tname{}(M), whichever executed more.
The last columns report the ground truth coverage, computed over the
101 sampled APIs.}

\subsubsection{\tname{} vs. \fan{}}
\rev{
We first compare \tname{}(M) with \fan{}, and show that
\tname{}(M) consistently outperforms \fan{} in terms of input quality and efficiency, while also achieving better ground truth coverage.
}

\textbf{Inputs Quality.}
Compared with \fan{}, incorporating the constraints extracted by \tname{}(M) substantially
improves the quality of generated inputs.
Across all 1,100 APIs, \tname{}(M) generates on average 34,166.40 valid
inputs with a pass rate of 44.81\%, whereas \fan{} generates 30,732.49
valid inputs with a pass rate of 29.12\%.
This corresponds to an increase of 11.17\% in the number of valid
inputs and a 53.88\% relative improvement in pass rate.

Considering individual libraries, \tname{}(M) outperforms \fan{} in
terms of both valid inputs and pass rate across all libraries except
\ulib{}.
For \ulib{}, both approaches achieve comparable pass rates, while
\fan{} produces more valid inputs.
A closer inspection reveals that \ulib{} APIs primarily impose
syntactic constraints (e.g., well-formed URLs or query strings), which
are already well captured by the base grammar used by \fan{}.
In contrast, the constraints extracted by \tname{} for \ulib{} APIs
mostly encode type information, which provides limited additional
guidance while introducing a modest overhead during constraint-aware
generation.

\rev{For the remaining libraries, \tname{}(M) achieves relative increases
in pass rate ranging from 37.77\% for \torch{} to 256.52\% for \sci{}.}
These results demonstrate that LLM-extracted constraints are
particularly effective for APIs whose requirements involve
non-trivial semantic and inter-parameter relationships that are not
captured by unconstrained grammars.

\textbf{Efficiency.}
In addition to improving input quality, \tname{} also increases
fuzzing efficiency.
Across all APIs, \tname{}(M) generates 55.72 valid inputs per second on
average, compared to 50.09 for \fan{}, yielding an efficiency gain of
11.23\%.
This improvement is consistent across four of the five evaluated
libraries.
The only exception is again \ulib{}, where \fan{} achieves higher
throughput for the same reasons discussed above.

\rev{\textbf{Ground Truth Coverage.}
Generating many valid inputs is useful only if they exercise different
behaviors of the API.
The ground truth coverage measures this aspect, as the percentage of
narrow constraints (regions of the valid input space) covered by at
least $k$ valid inputs.
Across the 101 sampled APIs, \tname{}(M) covers 70.71\%, 65.61\% and
64.08\% of the 980 narrow constraints with at least 1, 50 and 100
valid inputs, respectively, against 66.33\%, 53.57\% and 50.82\% for
\fan{}.
The difference is small for $k = 1$ (\fan{} even covers slightly more
narrow constraints in \np{}), but it grows with $k$ (12.04 percentage
points for $k = 50$ and 13.26 for $k = 100$), and \tname{}(M) covers at
least as many narrow constraints as \fan{} in every library for
$k \geq 50$.
\fan{} reaches many regions of the valid input space with a few valid
inputs, while \tname{}'s constraints allow it to generate many valid inputs in
each of them.
In \ulib{}, both approaches cover exactly the same narrow constraints
(61.05\%), since the inputs of both are produced by the same base URL
grammar.}

\rev{\subsubsection{\tname{} vs. LLM(M)}

Next, we compare \tname{}(M) with the direct LLM baseline, LLM(M).
LLM-generated harnesses can generate many valid inputs quickly, but
explore the valid input space less effectively than \tname{}(M).

\textbf{Input Quality.}
The direct LLM baseline achieves the highest input quality.
Across all APIs, LLM(M) generates on average 44,170.63 valid inputs with
a pass rate of 63.44\%, \ie{} 29.28\% more valid inputs and 18.63
percentage points more pass rate than \tname{}(M).
LLM(M) achieves a higher pass rate than \tname{}(M) in \ulib{},
\torch{} and \tf{}, a comparable one in \sci{} (75.59\% vs.\
75.37\%), and a lower one in \np{} (74.56\% vs.\ 78.55\%).
This is expected: the LLM writes an input generator that directly
builds the API arguments, and it can encode the knowledge it has about
the API (\eg{} from its training data) in the generator, beyond what
the documentation states.

\textbf{Efficiency.}
LLM(M) is by far the most efficient approach: it generates 1,551.85
valid inputs per second on average, 27.85 times more than \tname{}(M),
and it is the most efficient approach in every library.
Calling an LLM-written generator is a plain Python function call,
whereas \fan{} has to search for inputs that satisfy the grammar and its
constraints.

\textbf{Ground Truth Coverage.}
However, a high pass rate and efficiency do not imply that the
generated inputs explore the valid input space.
Despite generating more valid inputs, LLM(M) covers fewer narrow
constraints than \tname{}(M) for every $k$: 63.16\%, 60.61\% and 59.80\%
for $k$ = 1, 50 and 100, against 70.71\%, 65.61\% and 64.08\%.
For $k = 1$, it covers even fewer narrow constraints than \fan{}
(66.33\%).
The gap with \tname{}(M) is largest in \np{} (68.38\% vs.\ 83.82\% for
$k = 1$), \torch{} (59.57\% vs.\ 70.62\%) and \tf{} (55.21\% vs.\
64.86\%), which are the libraries with the most complex APIs.
LLM-written generators fix many of the choices that a grammar leaves
open (\eg{} the dtypes or ranks of the tensors), so their inputs,
although mostly valid, repeatedly fall into the same regions of the
valid input space.
This also explains why the coverage of LLM(M) barely decreases with $k$
(from 63.16\% to 59.80\%): it generates many valid inputs in the regions
it reaches, but it reaches fewer of them.
\tname{}, instead, leaves the generation to the grammar-based fuzzer,
which explores all the alternatives allowed by the grammar and the
extracted constraints.
LLM(M) only achieves a clearly higher coverage than \tname{}(M) in
\ulib{} (77.89\% vs.\ 61.05\% for $k = 1$), and a slightly higher one in
\sci{} for $k = 100$ (61.34\% vs.\ 60.50\%).
In \ulib{}, the coverage of \tname{}(M) is limited by the base URL
grammar, which does not produce some of the URL forms that LLM(M)
generates.}

\begin{tcolorbox}[
  colback=gray!10,
  colframe=gray!40,
  boxrule=0.4pt,
  arc=3pt,
  left=6pt,
  right=6pt,
  top=6pt,
  bottom=6pt
]
\textbf{RQ1 Answer.}
Overall, by automatically extracting semantic constraints from documentation,
\tname{} improves grammar-based fuzzing by generating significantly
more valid inputs (+11.17\%) with substantially higher pass rates
(+53.88\%), while also increasing valid-input throughput.
\rev{Directly generating harnesses and inputs with a LLM yields higher pass rates
(63.44\% vs.\ 44.81\%) and throughput, but the generated inputs
explore less of the valid input space: \tname{} achieves the highest
ground truth coverage for every $k$ (\eg{} 70.71\% of the narrow
constraints, against 66.33\% for \fan{} and 63.16\% for LLM(M)).}
\end{tcolorbox}

\subsection{RQ2: Effectiveness of the constraints extracted by \tname{}}
\label{sec:rq2-results}

\begin{table}
  \centering
  \setlength{\tabcolsep}{4pt}
  \caption{\label{tab:constraints-precision-recall} Precision and recall of constraints extracted by
    \tname{}(M) for the sample of 101 APIs
    , compared with the manually built ground truth.}
  \renewcommand{\arraystretch}{1.1}
  \setlength{\arrayrulewidth}{0.1pt}
  \setlength{\dashlinedash}{3pt}
  \setlength{\dashlinegap}{3pt}
  \begin{tabular}{lrrrrrr}
    \toprule
    & \textbf{Numpy} & \textbf{Scipy} & \textbf{\torch{}} & \textbf{\tf{}} & \textbf{Urllib} & \cellcolor{gray!15}\textbf{All} \\
    \midrule
    APIs & 20 & 15 & 30 & 25 & 11 & \cellcolor{gray!15}101 \\
    Ground Truth ($\mathit{GT}$) & 22 & 46 & 41 & 110 & 3 & \cellcolor{gray!15}222 \\
    \hdashline
    Inferred by \tname{} ($I$) & 45 & 43 & 64 & 102 & 10 & \cellcolor{gray!15}264 \\
    Correct ($C$) & 27 & 33 & 32 & 84 & 7 & \cellcolor{gray!15}183 \\
    GT Covered ($\mathit{GT}_{c}$) & 16 & 30 & 28 & 82 & 1 & \cellcolor{gray!15}157 \\
    \hdashline
    Precision (\%, $C / I$) & 60.0\% & 76.7\% & 50.0\% & 82.4\% & 70.0\% & \cellcolor{gray!15}\textbf{69.3\%} \\
    Recall (\%, $\mathit{GT}_{c} / \mathit{GT}$) & 72.7\% & 65.2\% & 68.3\% & 74.5\% & 33.3\% & \cellcolor{gray!15}\textbf{70.7\%} \\
    \bottomrule
  \end{tabular}
\end{table}

\rev{Table~\ref{tab:constraints-precision-recall} reports, for each
library, the number of ground truth constraints,
the number of constraints inferred by \tname{}(M) and used for fuzzing (\ie{} after
filtering),
how many of them are correct,
how many ground truth constraints they cover,
and the resulting precision and recall.

\textbf{Precision.}
Across the 101 APIs, \tname{}(M) uses 264 constraints for fuzzing, of
which 183 are correct, yielding a precision of 69.3\%.
Precision is highest for \tf{} (82.4\%), whose raw operations document
the allowed data types of each argument in a structured way, and
\sci{} (76.7\%), and lowest for \torch{} (50.0\%) and \np{} (60.0\%).
Half of the 81 incorrect constraints (40) are over-restrictive: they
hold for the inputs described in the documentation, but exclude other
valid inputs.
A common case is excluding 0-D tensors or arrays, \eg{}
\CodeIn{num\_d(x) > 0} for \CodeIn{numpy.floor}, or
\CodeIn{num\_d(input) >= 1} for \CodeIn{torch.isposinf} and
\CodeIn{torch.prod}, which also accept scalars.
Other over-restrictive constraints come from reading a typical usage
as a requirement, as for \CodeIn{torch.\_C.\_nn.linear}, where the
LLM requires \CodeIn{bias} to have exactly as many elements as the
output features, while a broadcastable \CodeIn{bias} of size 1 is also
valid.
Over-restrictive constraints do not produce invalid inputs, but they
prevent \tname{} from exploring part of the valid input space, which
explains some of the narrow constraints it misses in RQ1.
The remaining incorrect constraints are wrong in other ways (\eg{}
they misplace a condition, or relate the wrong arguments).

The filtering step of \tname{} contributes to precision: Mistral
extracts 410 constraints for the 101 APIs, of which 146 are discarded,
most of them incorrect (84).
Filtering raises precision from 59.8\% (245 correct out of 410) to 69.3\%, without discarding any
constraint needed to cover the ground truth.

\textbf{Recall.}
The constraints used by \tname{}(M) cover 157 of the 222 ground truth
constraints, yielding a recall of 70.7\%.
Recall is similar across \np{} (72.7\%), \torch{} (68.3\%), \sci{} (65.2\%)
and \tf{} (74.5\%).
For \ulib{}, recall is low (33.3\%), but it is computed over only three
ground truth constraints, since the documentation of most \ulib{} APIs
states no input constraint.
Many uncovered ground truth constraints fall into two categories.
First, constraints on the values of tensors and arrays, such as
``\CodeIn{a} is not singular'' for \CodeIn{scipy.inv}, ``the matrix is
Hermitian positive-definite'' for \CodeIn{scipy.cholesky\_banded}, or
``input values are non-negative'' for \CodeIn{torch.bincount}.
These constraints cannot be expressed with the helper functions
available to the LLM, which reason about shapes and data types, since
the values of tensors and arrays are generated randomly.
Second, complex relations between the shapes of several arguments,
such as the shapes that \CodeIn{torch.vstack} and \CodeIn{torch.dstack}
accept after reshaping their inputs, which the LLM either omits or
approximates with a simpler constraint.}

\begin{tcolorbox}[
  colback=gray!10,
  colframe=gray!40,
  boxrule=0.4pt,
  arc=3pt,
  left=6pt,
  right=6pt,
  top=6pt,
  bottom=6pt
]
\rev{\textbf{RQ2 Answer.}
Most of the constraints that \tname{} extracts from the documentation
are correct (precision of 69.3\%), and they capture most of the
constraints stated in the documentation (recall of 70.7\%).
Half of the incorrect constraints are over-restrictive, which limits
the exploration of the valid input space but does not produce invalid
inputs, while many uncovered constraints refer to tensor values, which are
outside the scope of the constraint language, or to complex relations
between argument shapes.}
\end{tcolorbox}

\subsection{\rev{RQ3: Comparison with DocTer, ACETest, and Centaur}}

\begin{table}
  \centering
  \caption{\label{tab:vs-docter-summary} Performance when
    fuzzing 2K inputs for 302 \torch{} and \tf{} APIs. We compare
    DocTer, \tname{}(M) (uses \CodeIn{Mistral}) and
    \tname{}(G) (uses \CodeIn{GPT-4.1}). Reported values are averages
    across all APIs.}
  \renewcommand{\arraystretch}{1.1}
  \begin{tabular}{rllrrrr}
    \toprule
    \multirow{2}{*}{\textbf{APIs}} &
    \multirow{2}{*}{\textbf{Library}} &
    \multirow{2}{*}{\textbf{Approach}} & \multicolumn{2}{c}{\textbf{Inputs Quality}} & \multicolumn{2}{c}{\textbf{Efficiency}} \\
    \cmidrule(r){4-5}
    \cmidrule(r){6-7}
              & & & \textbf{Valid} & \textbf{Pass Rate} & \textbf{Time} & \textbf{Valid/s}
    \\
    \midrule
    152 & \torch{} & DocTer & 1007.3 & 50.4\% & 40.4s & 56.2 \\
     &  & \cellcolor{gray!15}\tname{}(M) & \cellcolor{gray!15}1444.1 & \cellcolor{gray!15}72.4\% & \cellcolor{gray!15}89.1s & \cellcolor{gray!15}\textbf{74.2} \\
     &  & \cellcolor{gray!15}\tname{}(G) & \cellcolor{gray!15}1491.6 & \cellcolor{gray!15}\textbf{74.6\%} & \cellcolor{gray!15}120.5s & \cellcolor{gray!15}73.0 \\
    \midrule
    150 & \tf{} & DocTer & 853.3 & 42.7\% & 19.3s & \textbf{110.4}  \\
     &  & \cellcolor{gray!15}\tname{}(M) & \cellcolor{gray!15}1179.8 & \cellcolor{gray!15}59.0\% & \cellcolor{gray!15}41.4s & \cellcolor{gray!15}109.5 \\
     &  & \cellcolor{gray!15}\tname{}(G) & \cellcolor{gray!15}1319.9 & \cellcolor{gray!15}\textbf{66.0\%} & \cellcolor{gray!15}47.2s & \cellcolor{gray!15}109.3 \\
    \midrule
    302 & All & DocTer & 930.8 & 46.5\% & 29.9s & 83.1 \\
     &  & \cellcolor{gray!15}\tname{}(M) & \cellcolor{gray!15}1312.5 & \cellcolor{gray!15}65.7\% & \cellcolor{gray!15}65.4s & \cellcolor{gray!15}\textbf{91.7} \\
     &  & \cellcolor{gray!15}\tname{}(G) & \cellcolor{gray!15}1406.3 & \cellcolor{gray!15}\textbf{70.3\%} & \cellcolor{gray!15}84.1s & \cellcolor{gray!15}91.1 \\
    \bottomrule
  \end{tabular}
\end{table}

\subsubsection{\rev{Comparison with DocTer}}
\rev{The aim of this comparison is to assess whether LLM-based
  constraint extraction improves valid-input generation and coverage
  over rule-based extraction from the same source of information: API
  documentation.}
For this comparison we choose DocTer~\cite{docter2022}, a
state-of-the-art documentation-based black-box fuzzer for DL libraries.
Table~\ref{tab:vs-docter-summary} summarizes the results obtained by
\tname{} and DocTer when generating 2,000 inputs per API for \torch{}
and \tf{}.
The table reports the average number of valid inputs, pass rate,
execution time, and number of valid inputs generated per second across
all APIs.

Overall, \tname{} substantially outperforms DocTer in both input
quality and fuzzing efficiency.
Across the 302 analyzed APIs, \tname{}(G) is the best-performing
configuration, generating on average 1,406.3 valid inputs with a pass
rate of 70.3\%, compared to DocTer’s 930.8 valid inputs and 46.5\% pass
rate.
In terms of efficiency, \tname{}(G) produces 91.1 valid inputs per
second, whereas DocTer achieves 83.1.

\textbf{Pass Rate.}
Both \tname{} variants significantly outperform DocTer in pass rate.
For \torch{} APIs, \tname{}(M) and \tname{}(G) improve pass rate over
DocTer by 22.0\% and 24.2\%, respectively.
For \tf{} APIs, the improvements are 16.3\% and 23.3\%.
Considering all APIs together, \tname{}(M) and \tname{}(G) improve pass
rate by 19.2\% and 23.8\%, respectively.
These gains directly reflect \tname{}’s ability to extract more precise
and semantically complete constraints from documentation.

\begin{table}[t]
  \small
  \centering
  \setlength{\tabcolsep}{4pt}
  \renewcommand{\arraystretch}{0.9}
  \caption{\label{tab:torch-coverage}
  Comparison of code coverage achieved by DocTer, \tname{}(M) and \tname{}(G) on \torch{} APIs.
  We report the number of lines and branches covered each approach when fuzzing 2K inputs.}
  \begin{tabular}{lccrr}
    \toprule
    \multirow{2}{*}{\textbf{Approach}} &
    \multirow{2}{*}{\textbf{\#Lines}} &
    \multirow{2}{*}{\textbf{\#Branches}}&
    \multicolumn{2}{c}{\textbf{Improvement}}\\
    \cmidrule(r){4-5}
              &  & &
              \textbf{\#Lines} & \textbf{\#Branches}
    \\
    \midrule
    DocTer & 41173.4 & 8550.1  & - & - \\
    \cellcolor{gray!15}\tname{}(M) & \cellcolor{gray!15}41221.4 & \cellcolor{gray!15}8560.2 & \cellcolor{gray!15}+48.0 & \cellcolor{gray!15}+10.1 \\
    \cellcolor{gray!15}\tname{}(G) & \cellcolor{gray!15}41226.7 & \cellcolor{gray!15}8563.2 & \cellcolor{gray!15}\textbf{+53.3} & \cellcolor{gray!15}\textbf{+13.1} \\
    \bottomrule
  \end{tabular}
\end{table}

\textbf{Coverage.}
Table~\ref{tab:torch-coverage} reports code coverage results for the
\torch{} APIs.
Compared to DocTer, \tname{}(G) covers on average 53.3 additional lines
and 13.1 additional branches, while \tname{}(M) covers 48.5 more lines
and 10.1 more branches.
These results indicate that \tname{}’s constraints enable the fuzzer to
generate inputs that exercise deeper and more diverse execution paths.

\textbf{Time.}
\tname{} requires more time than DocTer to generate inputs.
On average, DocTer completes input generation in 29.9 seconds, while
\tname{}(M) and \tname{}(G) require 65.4 and 84.1 seconds, respectively.
This overhead is expected, as \tname{} extracts and enforces a richer
set of constraints, increasing the effort required to generate
constraint-satisfying inputs.
However, this cost is offset by the higher input quality and increased
valid-input throughput.

\textbf{Valid Inputs per Second.}
\tname{} outperforms DocTer in terms of valid inputs generated per
second.
Across all APIs, DocTer generates 83.1 valid inputs per second, whereas
\tname{} produces over 91, corresponding to approximately eight
additional valid inputs per second.
While this improvement may appear modest, it accumulates substantially
over time: in a typical fuzzing campaign with ten 24-hour runs, this
difference translates to roughly 300,000 additional valid inputs.
On average, \tname{}(M) produces 75.6\% unique inputs per API, compared
to 72.9\% for \tname{}(G) and 74.3\% for DocTer.
DocTer outperforms \tname{} in valid-input throughput on only 64 of the
302 APIs (21.2\%), whereas \tname{} is superior on the remaining 238
APIs (78.8\%).

\begin{table}
  \centering
  \scriptsize
  \setlength{\tabcolsep}{3pt}
  \caption{\label{tab:acetest-pipeline} \rev{Impact of documentation-based
      constraints on the performance of ACETest. ACETest+DocTer,
      ACETest+\tname{}(M)
      and ACETest+\tname{}(G)
      represent ACETest extended with constraints extracted
      by DocTer, \tname{}(M) and \tname{}(G),
      respectively.
      We report the averages when fuzzing 2K inputs per API.
      Pass rate = valid / executed (same executions); Valid / Gen.
    (same generated inputs); Valid/s = total valid inputs / total time (same time). Filter Accuracy is estimated
    against ACETest: Valid Lost estimates valid inputs wrongly filtered, and Accuracy = Invalid Avoided /
    Filtered.}}
  \renewcommand{\arraystretch}{1.1}
  \begin{tabular}{lrrrrrrrrrrr}
    \toprule
    \multirow{2}{*}{\textbf{Approach}} & \multicolumn{3}{c}{\textbf{Inputs (2K)}} & \multicolumn{2}{c}{\textbf{Inputs Quality}} & \multicolumn{2}{c}{\textbf{Efficiency}} & \multicolumn{4}{c}{\textbf{Filter Accuracy}} \\
    \cmidrule(r){2-4}
    \cmidrule(r){5-6}
    \cmidrule(r){7-8}
    \cmidrule(r){9-12}
    & \textbf{Filtered} & \textbf{Executed} & \textbf{Valid} & \textbf{Pass Rate} & \textbf{Valid / Gen.} & \textbf{Time} & \textbf{Valid/s} & \textbf{Filtered} & \textbf{Valid Lost} & \textbf{Invalid Avoided} & \textbf{Accuracy} \\
    \midrule
    ACETest & - & 1,991.1 & 1,154.0 & 57.7\% & 57.7\% & 64.5s & 17.9 & - & - & - & - \\
    ACETest+DocTer & 355.2 & 1,644.8 & 967.7 & 61.3\% & 48.4\% & 54.8s & 17.7 & 346.3 & 186.4 & 159.9 & 46.2\% \\
    \cellcolor{gray!15}ACETest+\tname{}(M) & \cellcolor{gray!15}593.0 & \cellcolor{gray!15}1,407.0 & \cellcolor{gray!15}929.1 & \cellcolor{gray!15}68.6\% & \cellcolor{gray!15}46.5\% & \cellcolor{gray!15}39.6s & \cellcolor{gray!15}23.5 & \cellcolor{gray!15}584.1 & \cellcolor{gray!15}224.9 & \cellcolor{gray!15}359.2 & \cellcolor{gray!15}61.5\% \\
    \cellcolor{gray!15}ACETest+\tname{}(G) & \cellcolor{gray!15}425.2 & \cellcolor{gray!15}1,574.8 & \cellcolor{gray!15}1,112.1 & \cellcolor{gray!15}\textbf{69.2\%} & \cellcolor{gray!15}55.6\% & \cellcolor{gray!15}45.7s & \cellcolor{gray!15}\textbf{24.3} & \cellcolor{gray!15}416.3 & \cellcolor{gray!15}42.0 & \cellcolor{gray!15}374.3 & \cellcolor{gray!15}\textbf{89.9\%} \\
    \bottomrule
  \end{tabular}
\end{table}

\subsubsection{\rev{Comparison with ACETest}}
\rev{The aim of this comparison is to assess whether
  documentation-derived constraints complement constraints extracted
  from implementation. We augment ACETest~\cite{acetest2023}, a
  state-of-the-art white-box fuzzer that extracts constraints from
  input validation paths in the code, with documentation-based
  filtering and distinguish the effect of this filtering from
  improvements in input generation.}

Table~\ref{tab:acetest-pipeline} reports results for ACETest and three
extended variants that incorporate constraints from DocTer,
\tname{}(M), and \tname{}(G).

\rev{The extended configurations discard the generated inputs that
violate the documentation-based constraints before execution, so they
execute fewer inputs than ACETest.
Out of the 2K inputs generated per API, DocTer's constraints filters 355.2
inputs on average, \tname{}(M)'s constraints filter 593.0, and \tname{}(G)'s constraints filter
425.2, executing 1,644.8, 1,407.0, and 1,574.8 inputs, respectively.
ACETest has no documentation-based filter, and executes 1,991.1 inputs
on average, as its runs stop early for a few APIs.
We therefore compare the configurations under three budgets: the same
number of executions (pass rate), the same number of generated inputs
(Valid / Gen.), and the same time (Valid/s).}

\textbf{Input Quality.}
\rev{ACETest achieves a pass rate of 57.7\%.
Extending ACETest with DocTer constraints increases the pass rate to
61.3\%, while the constraints extracted by
\tname{} raise it to 68.6\% with \tname{}(M) and 69.2\% with
\tname{}(G), an improvement of up to 11.5 percentage points.
That is, under the same number of executions, \tname{}'s constraints
lead to more valid inputs.
However, filtering also discards some inputs that would have been
valid, so none of the extended configurations increases the number of
valid inputs obtained from the same 2K generated inputs:
The proportion of valid inputs among generated inputs (Valid / Gen.)
drops from 57.7\% for ACETest to 48.4\% for ACETest+DocTer and 46.5\%
for ACETest+\tname{}(M), while ACETest+\tname{}(G) remains close to
ACETest (55.6\%).}

\textbf{Efficiency.}
\rev{As filtering avoids executing inputs that would fail, the extended
configurations are also faster: ACETest takes 64.5 seconds per API on
average, while ACETest+\tname{}(M) and ACETest+\tname{}(G) take 39.6
and 45.7 seconds, respectively, including the time spent checking the
documentation-based constraints.
Under the same time budget for all the APIs, ACETest generates 17.9 valid inputs per second
and ACETest+DocTer 17.7, while ACETest+\tname{}(M) and
ACETest+\tname{}(G) generate 23.5 and 24.3 valid inputs per second,
31\% and 36\% more than ACETest.
The median of the valid inputs per second of each API shows the same
trend (39.7 for ACETest, and 46.9 and 56.9 for ACETest+\tname{}(M) and
ACETest+\tname{}(G)).}

\textbf{Filter Accuracy.}
\rev{As all configurations use the same ACETest generator, we estimate
the accuracy of the filters based on documentation by comparing each
extended configuration with ACETest: the valid inputs lost with respect
to ACETest estimate the valid inputs wrongly filtered, and the invalid
executions avoided correspond to filtered inputs that would have failed.
The constraints of \tname{}(G) are the most accurate: out of the 416.3
inputs filtered per API, 374.3 (89.9\%) would have failed, losing only
42.0 valid inputs, on average.
\tname{}(M) is less accurate (61.5\%): it avoids 359.2 invalid
executions but loses 224.9 valid inputs.
DocTer's constraints are the least accurate (46.2\%), losing more valid
inputs (186.4) than the invalid executions they avoid (159.9).}

\textbf{Coverage.}
Table~\ref{tab:torch-coverage-acetest} presents coverage results for
\torch{} APIs.
Across the entire codebase, ACETest covers approximately 38K lines and
7.9K branches.
Augmenting ACETest with DocTer inputs increases coverage by over 3,000
lines and 689 branches.
Using \tname{}’s inputs yields even larger gains: \tname{}(M) improves
coverage by 3,238 lines and 727 branches, while \tname{}(G) improves
coverage by 3,182 lines and 715 branches.
A similar trend is observed when restricting coverage to the
\CodeIn{aten/src/ATen} component, which contains the core C++
implementations of PyTorch operators.

\begin{table}[t]
  \centering
  \setlength{\tabcolsep}{4pt}
  \caption{\label{tab:torch-coverage-acetest} Average number of
  lines and branches covered by ACETest, ACETest+DocTer,
  ACETest+\tname{}(M) and ACETest+\tname{}(G)
  on \torch{} APIs.}
  \renewcommand{\arraystretch}{1.1}
  \setlength{\arrayrulewidth}{0.1pt}
  \setlength{\dashlinedash}{3pt}
  \setlength{\dashlinegap}{3pt}
  \begin{tabular}{llccrr}
    \toprule
    \multirow{2}{*}{\textbf{Component}} &
    \multirow{2}{*}{\textbf{Approach}} &
    \multirow{2}{*}{\textbf{\#Lines}} &
    \multirow{2}{*}{\textbf{\#Branches}}&
    \multicolumn{2}{c}{\textbf{Improvement}}\\
    \cmidrule(r){5-6}
              & & & &
              \textbf{\#Lines} & \textbf{\#Branches}
    \\
    \midrule
    \multirow{4}{*}{All code} & ACETest & 38258.0 & 7907.0 & - & - \\
     & ACETest+DocTer & 41340.1 & 8596.0 & +3082.1 & +689.0 \\
     & \cellcolor{gray!15}ACETest+\tname{}(M) & \cellcolor{gray!15}41495.8 & \cellcolor{gray!15}8633.9 & \cellcolor{gray!15}\textbf{+3237.8} & \cellcolor{gray!15}\textbf{+726.8} \\
     & \cellcolor{gray!15}ACETest+\tname{}(G) & \cellcolor{gray!15}41439.5 & \cellcolor{gray!15}8622.4 & \cellcolor{gray!15}+3181.5 & \cellcolor{gray!15}+715.4 \\
    \hdashline
    \multirow{4}{*}{\CodeIn{aten/src/ATen}} & ACETest & 5252.0 & 7249.0 & - & - \\
     & ACETest+DocTer & 6857.0 & 7662.8 & +1605.0 & +413.8 \\
     & \cellcolor{gray!15}ACETest+\tname{}(M) & \cellcolor{gray!15}6942.2 & \cellcolor{gray!15}7685.2 & \cellcolor{gray!15}\textbf{+1690.2} & \cellcolor{gray!15}\textbf{+436.2} \\
     & \cellcolor{gray!15}ACETest+\tname{}(G) & \cellcolor{gray!15}6921.5 & \cellcolor{gray!15}7682.6 & \cellcolor{gray!15}+1669.5 & \cellcolor{gray!15}+433.6 \\
    \bottomrule
  \end{tabular}
\end{table}

\providecommand{\centaur}{\textsc{Centaur}}

\rev{%
\subsubsection{Comparison with Centaur}
\label{sec:centaur}
The aim of this comparison is to assess the tradeoffs between extracting constraints
from documentation alone and learning them with execution feedback, considering
validity, semantic diversity, over-restriction, coverage, and cost.
Centaur~\cite{centaur2026} is a closely related recent LLM-based approach:
it proposes candidate rules from documentation and error messages, learns invariants
by executing example inputs, and uses Z3 to generate and validate abstract inputs.
During fuzzing, it repeatedly concretizes these stored inputs with fresh tensor values.
\tname{} instead extracts constraints in one LLM call per API, without executing the
library before fuzzing, and generates new inputs throughout the campaign.

We select Centaur because it shares \tname{}'s constraint-based, per-API workflow,
whereas TitanFuzz~\cite{deng2023}, FuzzGPT~\cite{FuzzGPT2024}, and DFuzz~\cite{dfuzz2025}
generate or mutate test programs.
Centaur's ICSE~2026 evaluation~\cite{centaur2026}, Section~5.2, compares it with
TitanFuzz, ACETest, and Pathfinder on overlapping APIs under 180-second fuzzing budgets.
It reports significantly higher validity and higher average coverage overall,
although coverage differences against TitanFuzz and ACETest are not statistically significant.
This makes Centaur a strong recent baseline, without establishing a transitive ranking
against those tools or replacing direct comparisons with FuzzGPT and DFuzz,
which Centaur does not evaluate experimentally.

\paragraph{Setup.}
Of the 302 APIs used for the DocTer and ACETest comparisons, Centaur supports 264
(136 \torch{}, 128 \tf{}), comprising 333 signature variations.
We match APIs by name or by verifying that aliases denote the same Python object.
We also examine the 141 APIs (76 \torch{}, 65 \tf{}) for which Centaur's authors
publish results and ship invariants for every variation (the \emph{favourable subset}).
Centaur follows its default workflow (commit \texttt{2d72c5b}), reusing shipped
invariants and learning missing ones with a 1,200-second budget; abstract-input
generation receives 3,600 seconds per variation.
TensorFlow variations with no abstract input are retried using the repository's
Gemini examples, and steps exceeding 32\,GB are retried once with 100\,GB.
We reuse the unchanged \tname{}(M) and \tname{}(G) grammars from the DocTer comparison;
one Mistral grammar, for \texttt{tf.math.floordiv}, is missing, leaving 263 APIs for (M).

Both tools fuzz each API for 600 seconds in three repetitions, counting only inputs
completed within the budget. Runs use the same CPU-only machine (AMD Ryzen
Threadripper 3960X, 12 physical cores, 251\,GB RAM, Ubuntu 22.04), library versions
(\torch{}~2.2.2, \tf{}~2.16.2), and one job per physical core, with jobs interleaved
in random order. Centaur fuzzing runs exceeding 32\,GB (40 runs on 16 APIs) are
retried once with 100\,GB; \tname{} counts oversized inputs as failures and restarts
its generator. Per-input timestamps also permit comparisons at 180 seconds and
at the first 2,000 inputs.

An input is valid if execution raises no exception; unlike Centaur's own validity
ratio, our pass rate does not count crashes or internal errors as valid.
For diversity, we count distinct \emph{abstract inputs}: the shape and dtype of
each tensor argument and the value of each other argument. We also count distinct
shape and dtype combinations. Per-input metrics are compared on the 152 APIs
(84 \torch{}, 68 \tf{}) where all three configurations produce valid inputs,
averaging over repetitions. We use paired Wilcoxon signed-rank tests and
Vargha--Delaney $\hat{A}_{12}$, the probability that Centaur's value exceeds
\tname{}'s (small, medium, and large effects at distances from 0.5 of 0.06, 0.14,
and 0.21). Coverage uses the instrumented \torch{} build of the earlier comparisons.
Our first-2,000-input pass rates reproduce \tname{}'s earlier results
(67.2\% vs.\ 67.3\% for M; 71.2\% vs.\ 71.2\% for G).
On 137 favourable-subset APIs with published results, Centaur's average pass rate
at 180 seconds is 93.3\%, exceeding its authors' reported 86.0\%.

\paragraph{Validity, throughput, and diversity.}
\label{sec:centaur-1}\label{sec:centaur-2}
\begin{table}\rev{%
  \centering
  \setlength{\tabcolsep}{5pt}
  \caption{\label{tab:centaur-apis}APIs for which each tool produces at least one valid input
    (600\,s, any of three repetitions). Favourable subset: APIs for which Centaur's authors publish
    results and ship learned invariants for every signature variation.}
  \renewcommand{\arraystretch}{1.1}
  \begin{tabular}{llrrrr}
    \toprule
    \textbf{APIs} & \textbf{Library} & \textbf{Total} & \textbf{Centaur} & \textbf{\tname{}(M)} & \textbf{\tname{}(G)} \\
    \midrule
    All supported & \torch{} & 136 & 86 & 131 & 132 \\
                  & \tf{}    & 128 & 77 & 112 & 120 \\
                  & Total    & 264 & 163 & 243 & 252 \\
    \midrule
    Favourable    & \torch{} & 76  & 73 & 75 & 75 \\
    subset        & \tf{}    & 65  & 64 & 57 & 62 \\
                  & Total    & 141 & 137 & 132 & 137 \\
    \bottomrule
  \end{tabular}
}\end{table}
Table~\ref{tab:centaur-apis} shows that \tname{} produces valid inputs for
243--252 APIs, against 163 for Centaur. On the favourable subset, the configurations
are comparable (132--137 vs.\ 137 of 141 APIs): \tname{}'s advantage largely arises
where Centaur must learn invariants missing from its released artifacts.

\begin{table}\rev{%
  \centering
  \setlength{\tabcolsep}{3pt}
  \caption{\label{tab:centaur-inputs}Valid inputs generated in 600\,s on the 152 APIs for which all
    tools produce valid inputs. Values are averages across APIs (of the averages over three repetitions);
    the pooled pass rate divides all valid inputs by all generated inputs. Distinct: distinct abstract
    inputs (dtype and shape of each tensor argument, value of each other argument).}
  \renewcommand{\arraystretch}{1.1}
  \begin{tabular}{lrlrrrrrrr}
    \toprule
    \multirow{2}{*}{\textbf{Library}} & \multirow{2}{*}{\textbf{APIs}} & \multirow{2}{*}{\textbf{Approach}} &
    \multicolumn{2}{c}{\textbf{Pass Rate}} & \multicolumn{2}{c}{\textbf{Efficiency}} & \multicolumn{3}{c}{\textbf{Diversity}} \\
    \cmidrule(r){4-5} \cmidrule(r){6-7} \cmidrule(r){8-10}
    & & & \textbf{Avg.} & \textbf{Pooled} & \textbf{Valid} & \textbf{Valid/s} & \textbf{Distinct} & \textbf{Dtypes} & \textbf{Shapes} \\
    \midrule
    \torch{} & 84 & Centaur        & 99.3\% & 99.9\% & 953,944 & 1,589.9 & 2,286  & 140.6 & 1,497 \\
             &    & \tname{}(M)    & 83.8\% & 93.5\% &  99,998 &   166.7 & 34,312 &  10.0 & 12,572 \\
             &    & \tname{}(G)    & 84.4\% & 93.1\% & 102,633 &   171.1 & 33,123 &   2.2 & 15,313 \\
    \midrule
    \tf{}    & 68 & Centaur        & 91.6\% & 92.5\% & 324,776 &   541.3 & 2,915  &   6.0 & 1,284 \\
             &    & \tname{}(M)    & 71.5\% & 86.0\% &  94,272 &   157.1 & 17,313 &   7.0 & 10,661 \\
             &    & \tname{}(G)    & 76.9\% & 88.2\% & 100,525 &   167.5 & 19,320 &   7.5 & 11,427 \\
    \midrule
    All      & 152 & Centaur       & 95.8\% & 98.2\% & 672,474 & 1,120.8 & 2,568  &  80.4 & 1,402 \\
             &     & \tname{}(M)   & 78.3\% & 90.1\% &  97,436 &   162.4 & 26,707 &   8.7 & 11,717 \\
             &     & \tname{}(G)   & 81.1\% & 90.9\% & 101,690 &   169.5 & 26,948 &   4.6 & 13,575 \\
    \bottomrule
  \end{tabular}
}\end{table}
Where all configurations produce valid inputs (Table~\ref{tab:centaur-inputs}),
Centaur achieves a higher average pass rate (95.8\% vs.\ 78.3--81.1\%;
$p<0.001$, $\hat{A}_{12}=0.65$ and $0.64$), although all have a median of 100\%.
It also executes 6.6--6.9 times more valid inputs per second
($\hat{A}_{12}=0.81$), because concretizing stored abstract inputs is cheaper than
constraint-guided generation. The pass-rate comparison remains the same at
180 seconds and at the first 2,000 inputs.

Conversely, \tname{} generates about ten times more distinct abstract inputs:
26,707--26,948 per API against 2,568 ($p<0.001$, $\hat{A}_{12}=0.14$ and $0.10$),
and more on 136--146 of the 152 APIs. Its distinct shape combinations are also
more numerous (11,717--13,575 vs.\ 1,402).
At the first 2,000 inputs the distinct-input counts are similar
(933--998 vs.\ 1,011), but Centaur's count saturates as it reuses its stored inputs;
at 180 seconds \tname{} already generates about four times more.
The tools explore largely different tensor configurations: on the median API,
99.4--99.6\% of \tname{}'s configurations and 89.1--90.3\% of Centaur's are absent
from the other's generated inputs (148 APIs).
Centaur provides greater dtype diversity (80.4 combinations vs.\ 4.6--8.7),
reflecting restrictions in \tname{}'s grammars examined next.

\paragraph{Over-restriction.}\label{sec:centaur-3}
To test whether \tname{} excludes valid inputs, we translate Centaur's distinct
valid inputs into \tname{}'s format, parse them with its grammars, and check its
constraints. About 10\% (41,152 of approximately 400,000) use unsupported signature
variations and are excluded from this analysis.
For inputs outside the grammar, we isolate causes by repairing one feature at a
time; constraints are then checked on repaired inputs, skipping dtype constraints
after a dtype repair.

\begin{table}\rev{%
  \centering
  \setlength{\tabcolsep}{4pt}
  \caption{\label{tab:centaur-strictness}Centaur's distinct valid inputs (all repetitions) judged by
    \tname{}'s grammars and constraints, as a share of the inputs written in \tname{}'s input format.}
  \renewcommand{\arraystretch}{1.1}
  \begin{tabular}{lrr}
    \toprule
    & \textbf{\tname{}(M)} & \textbf{\tname{}(G)} \\
    \midrule
    Centaur valid inputs in \tname{}'s format  & 359,254 & 361,210 \\
    \midrule
    Accepted                                   & 50.9\% & 38.8\% \\
    Outside the grammar                        & 43.2\% & 60.0\% \\
    \quad dtype not allowed                    & 32.4\% & 49.2\% \\
    \quad negative number                      &  4.6\% &  3.5\% \\
    \quad several causes                       &  6.2\% &  7.2\% \\
    Rejected by a base constraint              & $<$0.1\% & $<$0.1\% \\
    Rejected by an LLM-extracted constraint    &  5.9\% &  1.2\% \\
    \midrule
    Accepted without the dtype and sign limits & 82.8\% & 89.5\% \\
    Per API: median share accepted             & 11.3\% &  9.9\% \\
    Per API: median share rejected by LLM constraints & 0\% & 0\% \\
    \bottomrule
  \end{tabular}
}\end{table}
The extracted constraints reject 5.9\% (M) and 1.2\% (G) of the translated inputs,
and none on the median API (Table~\ref{tab:centaur-strictness}). Some faithfully
encode documentation stricter than the implementation: \texttt{tf.raw\_ops.Softmax}
documents 2-D logits but accepts other ranks. Others are extraction errors, such
as requiring equal dtypes for \texttt{torch.logical\_or}.
Grammar restrictions exclude far more inputs: disallowed dtypes account for
32.4--49.2\%, and negative numbers for 3.5--4.6\%.
Without these two restrictions, acceptance rises to 82.8--89.5\%.
The per-API median acceptance is only 9.9--11.3\%, emphasizing that pooled
acceptance alone understates the limitation. Allowing all supported dtypes and
signed integers would address these grammar restrictions without changing extraction.

\paragraph{Coverage.}\label{sec:centaur-4}
We replay the first repetition's \torch{} inputs and measure libtorch\_cpu line
and branch coverage, including coverage beyond importing \torch{} and its harness
(38,269 lines, 7,908 branches). One replay (\tname{}(G), \texttt{torch.matrix\_power},
600 seconds) exceeds the one-hour limit and is excluded.

\begin{table}\rev{%
  \centering
  \setlength{\tabcolsep}{5pt}
  \caption{\label{tab:centaur-coverage}Coverage of libtorch\_cpu by the inputs of 600\,s (\torch{},
    first repetition), on average per API. Beyond baseline: lines beyond the 38,269 that importing \torch{}
    covers. Common: the APIs where all tools produce valid inputs; all: every \torch{} API, as each tool
    runs (a tool without valid inputs keeps the coverage of its invalid inputs).}
  \renewcommand{\arraystretch}{1.1}
  \begin{tabular}{llrrr}
    \toprule
    \textbf{APIs} & \textbf{Metric} & \textbf{Centaur} & \textbf{\tname{}(M)} & \textbf{\tname{}(G)} \\
    \midrule
    Common (83) & Lines           & 42,466 & 41,123 & 41,124 \\
                & Beyond baseline &  4,197 &  2,854 &  2,855 \\
                & Branches        &  8,882 &  8,539 &  8,543 \\
    \midrule
    All (135)   & Lines           & 40,954 & 41,269 & 41,312 \\
                & Beyond baseline &  2,685 &  3,000 &  3,043 \\
                & Branches        &  8,531 &  8,576 &  8,590 \\
    \bottomrule
  \end{tabular}
}\end{table}
On the 83 APIs where all configurations produce valid inputs, Centaur covers
1,343 more lines per API than \tname{}(M), and more on 82 APIs
($p<0.001$, $\hat{A}_{12}=0.90$). Its advantage persists at the first 2,000 inputs.
Across all 135 APIs, \tname{} covers slightly more on average, but the difference
is not significant ($p=0.10$ and $0.08$; Table~\ref{tab:centaur-coverage}).
The tools also reach different code: the two \tname{} configurations together
cover 62,500 lines and Centaur 57,404, with 9,599 lines exclusive to \tname{} and
4,503 exclusive to Centaur (4,106 vs.\ 1,001 in hand-written source files).
\tname{}'s exclusive coverage includes operator kernels, while Centaur's includes
dtype-specific arithmetic and BLAS kernels.

To investigate the common-API difference, we conduct a controlled replay using
the same harness, tensor values, and input counts for three sets: \tname{}'s
inputs, Centaur inputs allowed by \tname{}'s grammars and constraints, and all
translated Centaur inputs. On the 72 (M) and 70 (G) APIs supporting this comparison,
Centaur has no significant advantage within the shared input space
(57 and 37 lines more; $p=0.56$ and $0.60$).
Its full input set adds 428 and 419 lines over its restricted set ($p<0.001$).
Thus, 88--92\% of the full-set advantage in this controlled comparison comes from
inputs outside \tname{}'s modeled space. The main experiment additionally differs
in signature variations, modeled arguments (such as \texttt{out}), and harnesses.

\paragraph{Preparation cost, failures, and bug finding.}\label{sec:centaur-5}
Centaur uses 243 core-hours of preparation for 264 APIs, averaging 55 minutes
per API despite reusing shipped invariants. \tname{} extracts constraints in one
LLM call per API and generates grammars in seconds.
Centaur produces no valid inputs for 101 APIs: 68 yield no invariants, 32 yield no
abstract inputs, and one yields only failing executions. Of these failures,
72 concern APIs with incompletely shipped invariants, and only four belong to
the favourable subset. \tname{} fails to produce valid inputs for 21 (M) and 12 (G)
APIs. Its oversized inputs count as failures without stopping the campaign.

Centaur triggers no crash or internal error in 330 million inputs, while \tname{}
crashes \texttt{tf.raw\_ops.GatherNd} in all six runs (40 inputs in total).
Centaur learns no invariant and generates no input for this API.
Triaging these crashes reveals an integer overflow with \texttt{int16} indices
that can abort execution or silently disclose uninitialized memory.
We reported the defect and developed a fix merged upstream on October 29, 2026;
Section~\ref{sec:scalability-bugs} discusses the finding and its status.

\paragraph{Supporting ablation and complementarity.}
\label{sec:centaur-6}\label{sec:centaur-7}
Centaur's learner evaluates generic LLM-proposed predicates over argument tuples
and retains those supported by executed inputs. For the 215 signature variations
with shipped invariants, a median of six of 27 candidate rules survives
(30\%; 35\% pooled).
We further compare full Centaur, Centaur using \tname{}'s first 20 distinct valid
inputs instead of LLM-written examples (filtered through Centaur's oracle), and
the authors' ablation without documentation, error messages, feedback, example
rules, or rule refinement. Invariants are learned from scratch under the same budgets.
\textbf{Author check: the protocol currently states 60 APIs (40 ablation APIs plus
20 sampled failure cases), but Table~\ref{tab:centaur-followup} and the analysis
report groups of 40 and 24. Verify whether there are 60 unique APIs with four
in both groups, or 64 unique APIs, and reconcile the sampling description.}

\begin{table}\rev{%
  \centering
  \setlength{\tabcolsep}{4pt}
  \caption{\label{tab:centaur-followup}Centaur configurations with invariants learned from scratch:
    APIs with at least one valid input, and average pass rate on those APIs.}
  \renewcommand{\arraystretch}{1.1}
  \begin{tabular}{lrrrr}
    \toprule
    \textbf{Configuration} & \multicolumn{2}{c}{\textbf{40 ablation APIs}} & \multicolumn{2}{c}{\textbf{24 APIs failed in main run}} \\
    \cmidrule(r){2-3} \cmidrule(r){4-5}
    & \textbf{APIs} & \textbf{Pass Rate} & \textbf{APIs} & \textbf{Pass Rate} \\
    \midrule
    (a) Full Centaur                     & 33 & 94.3\% & 3 & 100\% \\
    (b) With \tname{}'s valid inputs     & 28 & 93.2\% & 5 & 100\% \\
    (c) Without LLM-side features        & 38 & 97.6\% & 4 & 100\% \\
    \bottomrule
  \end{tabular}
}\end{table}
Removing these LLM-side features does not reduce observed validity on the 40
ablation APIs (38 APIs, 97.6\%, vs.\ 33 APIs, 94.3\%, for full Centaur).
Execution-based learning and input validation remain in every configuration,
supporting their importance to Centaur's validity; this ablation does not remove
the LLM entirely.
Using \tname{}'s examples helps some APIs but loses others; combining the full
and alternative-example configurations yields valid inputs for 36 of 40 ablation
APIs and seven of 24 failure cases, versus 33 and three for full Centaur alone.

Across the main experiment, combining both \tname{} configurations with Centaur
produces valid inputs for 257 of 264 APIs and covers 67,003 \torch{} lines,
7\% more than \tname{} alone and 17\% more than Centaur alone, using the union of
their campaigns. This demonstrates complementary exploration, rather than a gain
under a fixed combined budget. Using execution feedback to widen \tname{}'s
grammars and remove refuted constraints is a direction for future work.

\paragraph{Threats to validity.}
Centaur's released rules and examples use Gemini; \tname{} uses Mistral Large and
GPT-4.1. Shipped Centaur invariants were learned on \torch{}~2.7.1 and \tf{}~2.19,
but evaluated here on \torch{}~2.2.2 and \tf{}~2.16.2; a 26-API pilot produced valid
inputs for more APIs on our versions (14 vs.\ 12).
Centaur models all signature variations, \tname{} one.
Memory handling differs as described above, and the diversity abstraction omits
tensor values, which may affect numerical edge cases.
Coverage is measured only on \torch{} and only in the first repetition;
Centaur's deterministic mode executes additional checks.
The controlled coverage replay was added after observing the main results to
investigate their cause; the main comparison is reported first.
}

\begin{tcolorbox}[
  colback=gray!10,
  colframe=gray!40,
  boxrule=0.4pt,
  arc=3pt,
  left=6pt,
  right=6pt,
  top=6pt,
  bottom=6pt
]
\rev{\textbf{RQ3 Answer.}
\tname{} improves valid-input generation and coverage over DocTer and
complements ACETest through documentation-derived filtering.
Compared with Centaur, \tname{} produces valid inputs for more APIs and
more distinct valid inputs, while Centaur achieves higher pass rates.
The two approaches explore largely different inputs and code, indicating
complementary strengths.}
\end{tcolorbox}

\subsection{\rev{RQ4: Scalability and Real-Issue Detection}}

\begin{table}
  \centering
  \setlength{\tabcolsep}{2pt}
  \caption{\label{tab:dogfuzz-scalability} Analysis of the scalability
    of \tname{} on 2,048 APIs. The success of the fuzzing
    process is measured with respect to the number of APIs for which a
    grammar was successfully generated.}
  \renewcommand{\arraystretch}{1.1}
  \begin{tabular}{llrrrrrr}
    \toprule
    \multirow{2}{*}{\textbf{Domain}} & \multirow{2}{*}{\textbf{Library}} & \multirow{2}{*}{\textbf{APIs}} & \multicolumn{2}{c}{\textbf{Grammar Generation}} & \multicolumn{3}{c}{\textbf{Fuzzing}} \\
    \cmidrule(r){4-5}
    \cmidrule(r){6-8}
    & & & \textbf{Success} & \textbf{\#Constraints} & \textbf{Success} & \textbf{Pass Rate} & \textbf{Time}
    \\
    \midrule
    Networking & Urllib & 12 & 12 (100\%) & 13 & 11 (91.7\%) & 99.0\% & 110.6m \\
    Scientific Computing & Scipy & 90 & 90 (100\%) & 287 & 63 (70.0\%) & 75.5\% & 1,248.8m \\
    Numerical Computing & Numpy & 320 & 317 (99.1\%) & 830 & 203 (64.0\%) & 78.7\% &  2,171.6m \\
    Deep Learning & \torch{} & 908 & 908 (100\%) & 1,343 & 726 (80.0\%) & 44.5\% & 8,628.8m \\
    Deep Learning & \tf{} & 718 & 716 (99.7\%) & 2,986 & 453 (63.3\%) & 34.1\% & 5,341.3m \\
    \midrule
    All APIs & & 2,048 & 2,043 (99.8\%) & 5,449 & 1,456 (71.3\%) & 47.8\% & 17,501.1m \\
    \bottomrule
  \end{tabular}
\end{table}

To assess scalability, we run \tname{}(M) on a
large set of 2,048 APIs from our subjects.
\rev{These APIs include 12 from \ulib{}, 90 from \sci{}, 320 from \np{},
908 from \torch{}, and 718 from \tf{}.}
\rev{We analyze grammar generation and fuzzing separately.
For grammar generation, we report whether a grammar is generated and
how many constraints are extracted.
For fuzzing, we report whether at least one constraint-satisfying
candidate is generated, the pass rate, and the time spent generating inputs.}
Table~\ref{tab:dogfuzz-scalability} summarizes the results.

\textbf{Grammar Generation.}
\tname{} successfully
generates grammars for 2,043 out of the 2,048 APIs (99.8\%).
\rev{The LLM extracted 7,130 constraints in total. Filtering discarded
1,681, leaving 5,449 constraints incorporated into the grammars.}
On average, 2.7 constraints were extracted per API.

\tname{} failed to produce a grammar for
only 5 APIs (0.2\%).
\rev{The main reason for failure is that these APIs have parameters}
that are not currently supported by \tname{} (e.g., lists of strings or lists of floats).
Including support for these parameters
is part of our future work.

\begin{figure}[t]
  \centering
  \scriptsize
  \begin{subfigure}[t]{.49\columnwidth}
  \includegraphics[width=\linewidth]{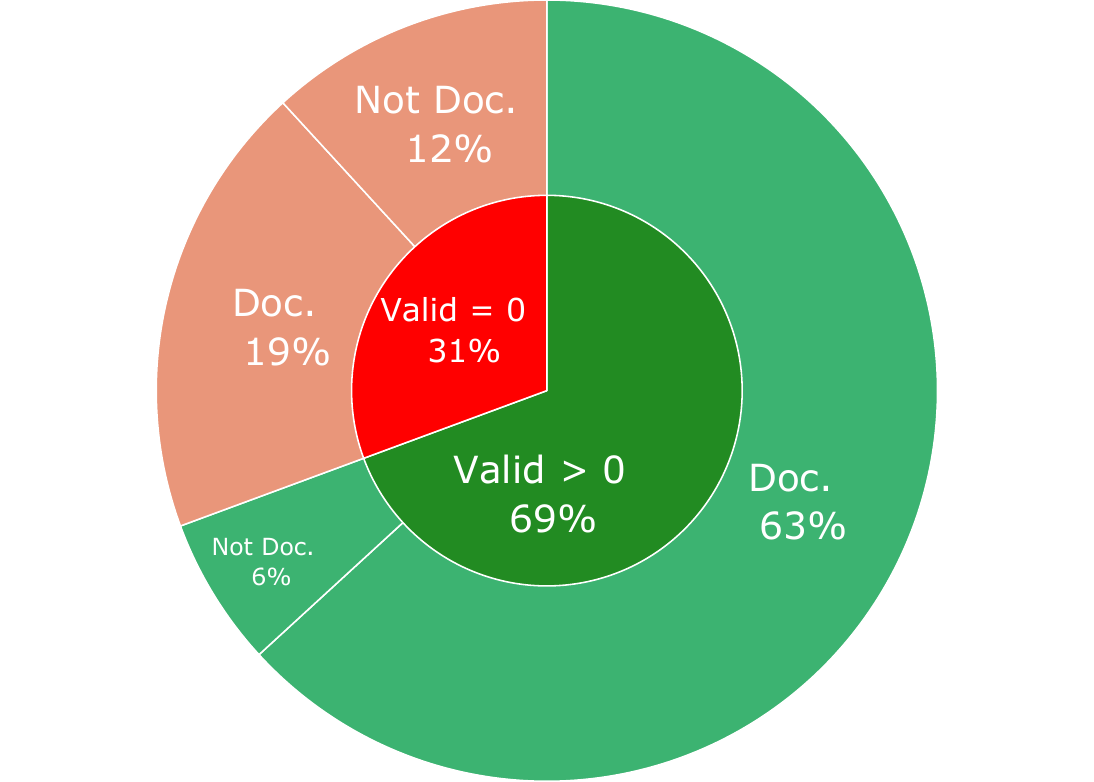}
  \caption{Successfully Fuzzed APIs.}
  \end{subfigure}
  \begin{subfigure}[t]{.49\columnwidth}
  \includegraphics[width=\linewidth]{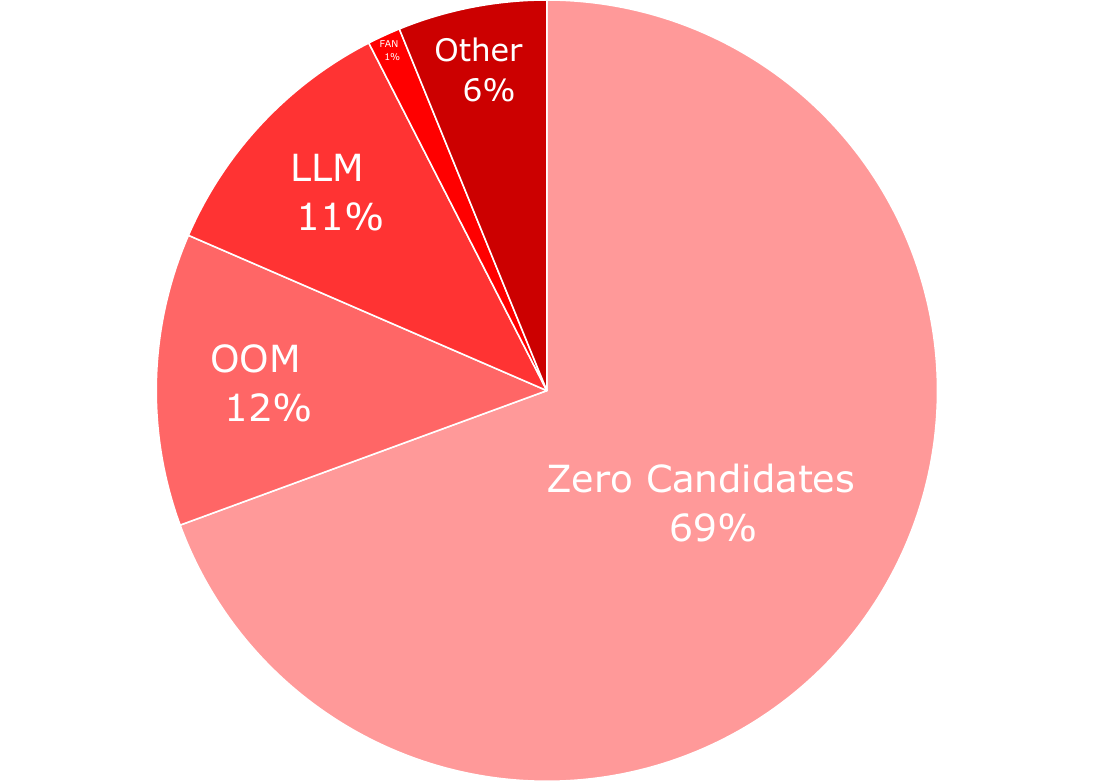}
  \caption{Errors during API Fuzzing.}
  \end{subfigure}
  \caption{Performance of \tname{} on the 2,043 APIs for which a
    grammar was generated. Figure (a) focuses on the
    1,456 successfully fuzzed APIs, and shows the proportion of APIs
    for which at least one valid input was generated (Valid > 0), and
    whether these APIs had documentation (Doc.) or not (No Doc.).
    Figure (b) focuses on the 587 APIs that raised an exception during
    fuzzing, showing the distribution of the errors.}
  \label{fig:scalability-plots}
\end{figure}

\textbf{Fuzzing.} Out of the 2,043 APIs for which a grammar was
successfully generated, \tname{} successfully performed the fuzzing
process for 1,456 APIs (71.3\%), with an average pass rate of 47.8\%
\rev{in a total of 17,501.1 minutes ($\sim$291~hours) on a single processor.}

Figure~\ref{fig:scalability-plots}(a) shows the performance
on these APIs.
Notably, for 1,010 APIs (69.4\% \rev{of the successfully fuzzed APIs,
and 49.4\% of the 2,043 APIs with a grammar}), \tname{} generated at
least one valid input while fuzzing the API.
\rev{Most of these APIs (920) have documentation available,}
which indicates that the documentation-based constraints
extracted by \tname{} were effective in guiding the fuzzing process.
For 446 APIs (30.6\%), no valid inputs were generated.
\rev{Of these 446 APIs, 172 have no documentation
(\ie{} \CodeIn{__doc__} is empty), preventing \tname{} from extracting
documentation-derived constraints.}
\rev{The remaining 274 APIs have documentation, but \tname{} generates
no valid inputs for them.}
Overall, if we consider only the 1,194 APIs with available documentation,
\tname{} generated at least one valid input for 920 APIs (77\%),
which shows that \tname{} is effective in generating valid inputs
for APIs with documentation.

\rev{Fuzzing fails for 587 APIs (28.7\%).
Figure~\ref{fig:scalability-plots}(b) shows the distribution of failure causes.}
\rev{The most common failure is that the underlying constraint-aware
fuzzer, \fan{}, generates no candidates (69\% of failures).}
This may be because the constraints extracted by \tname{}
are either valid but too strict,
preventing \fan{}'s evolutionary process from finding
any valid inputs,
or because the constraints are unsatisfiable.
\rev{We leave mechanisms for handling this issue to future work.
One possibility is to impose a timeout on the evolutionary search,
then weaken the constraints and retry if no candidates are generated.}

Other reasons for failure include out-of-memory
errors (OOM, 12\%) due to the creation of very large input objects (arrays in
the case of \sci{} and \np{}, tensors in the case of \torch{} and \tf{}),
the inclusion of constraints that cause runtime
errors (LLM, 11\%),
other exceptions raised by the API (Other, 6\%),
and unexpected exceptions raised by \fan{} (FAN, 1\%).

\subsubsection{Bug Finding Analysis}
\label{sec:scalability-bugs}
\rev{
We also analyzed whether \tname{} could find bugs in the APIs during the scalability experiment.
The inputs recorded as failing during fuzzing raise Python exceptions,
\ie{} the API rejects them, which is the expected behavior for invalid
inputs.
A crash in the native code of a library, instead, kills the fuzzing
process before it records any result.
To identify potential bugs, we analyzed the APIs for which the fuzzing process terminated abnormally.
Across all the libraries, there are 113 such APIs:
33 from \torch{}, 66 from \tf{}, 7 from \np{}, and 7 from \sci{}.
We replayed the fuzzing process of each of these APIs with the same
grammar and time budget, recording how the process ended.
For 25 APIs, 16 from \torch{} and 9 from \tf{},
the replay crashed again with a signal that indicates a
bug in the native code:
a segmentation fault (SIGSEGV),
an abort (SIGABRT, \eg{} due to heap corruption),
or an arithmetic exception (SIGFPE, \eg{} an integer division by zero).
The remaining APIs ran out of resources, and do not correspond to bugs:
19 were killed due to OOM, caused by very large
inputs (\eg{} \CodeIn{torch.eye} with \CodeIn{n=186931}), 23 exceeded
the time limit, and 46 did not crash when replayed (the process
completed or stopped with an error recorded by \tname{}, \eg{} a memory
allocation error).
In particular, all the abnormal terminations of \np{} and \sci{} are
due to memory or time limits.

\begin{table}[t]
  \centering
  \caption{\label{tab:bug-finding} \rev{Bug-finding results of \tname{}(M) in the scalability
    experiment: APIs with abnormal terminations of the fuzzing process
    (the process was killed abnormally), with crashes confirmed by
    replaying the fuzzing process, and with crashes still present in
    the latest nightly
    version.}}
  \renewcommand{\arraystretch}{1.1}
  \begin{tabular}{lrrr}
    \toprule
    \multirow{2}{*}{\textbf{Library}} & \multicolumn{3}{c}{\textbf{APIs}} \\
    \cmidrule(r){2-4}
    & \textbf{Abnormal Terminations} & \textbf{Confirmed Crashes} & \textbf{Not Fixed in Nightly} \\
    \midrule
    \torch{} & 33 & 16 & 7 \\
    \tf{} & 66 & 9 & \rev{1} \\
    \midrule
    All & 99 & 25 & \rev{8} \\
    \bottomrule
  \end{tabular}
\end{table}

Table~\ref{tab:bug-finding} shows the libraries for which we were able
to confirm crashes, \ie{} \torch{} and \tf{}.
In \torch{}, \tname{} crashed 16 APIs, of which 8 crash with a
segmentation fault, 4 with heap corruption, and 4 with an integer
division by zero.
In \tf{}, \tname{} crashed 9 APIs, 2 with a segmentation fault and 7 with
an abort, including the bug in \CodeIn{tf.raw\_ops.GatherNd}.
All these crashes are triggered by inputs that the APIs should reject
with an error, such as tensors with empty dimensions, out-of-range
dimensions, or tensors with incompatible shapes.

Finally, we checked whether these crashes are still present in the
latest version of the libraries.
For each crash, we built a standalone reproducer that only calls the
API with the crashing input, and ran it on the nightly version of the
library.
In \torch{} (nightly 2.16.0.dev20261105), 7 of the 16 crashes are still
present: 6 APIs still crash (\eg{} \CodeIn{torch.batch\_norm\_update\_stats}
and \CodeIn{torch.quantized\_lstm\_cell}), and 1 API
(\CodeIn{torch.\_fft\_r2c}) now fails an internal assertion that asks
users to report the bug.
For 6 of the remaining APIs, the nightly version rejects the crashing
input with an error, \ie{} the bug was fixed by adding input
validation, and the other 3 APIs no longer crash.

Of the nine TensorFlow APIs in which \tname{} exposed crashes, eight
no longer crash in the November 8 nightly (\texttt{tf-nightly}~2.23.0-dev20261108).
The remaining crash, in \CodeIn{tf.nn.conv2d}, has been reported, and a fix
proposed\footnote{Issue: \url{https://github.com/tensorflow/tensorflow/issues/130165},
proposed fix: \url{https://github.com/tensorflow/tensorflow/pull/130164}.}.
The most severe finding, in \CodeIn{tf.raw\_ops.GatherNd}, could silently
disclose uninitialized memory; we reported it and developed a fix that
was merged upstream on October 29, 2026\footnote{Issue:
\url{https://github.com/tensorflow/tensorflow/issues/129561}, merged fix:
\url{https://github.com/tensorflow/tensorflow/pull/129560}.}.

The GatherNd defect arises when the kernel counts index tuples in the
\CodeIn{int16} index type. With 32,768 or more tuples, the count can
overflow: some sizes cause an internal-check failure and abort, while
others cause the gather operation to be skipped and its uninitialized
output buffer to be returned. That buffer can contain data from previously
freed tensors. The same inputs with \CodeIn{int32} or \CodeIn{int64}
indices return correct results. Both failure modes reproduce on
TensorFlow~2.16.2, TensorFlow~2.19.0, and the October 2026 nightly checked
before the fix.

To distinguish fixed defects from version-dependent behavior, we also
replayed all nine TensorFlow reproducers on the same x86 machine, using
only the CPU, with TensorFlow~2.16.2 and two nightly versions.
On the September 5 nightly (\texttt{tf-nightly-cpu}~2.22.0-dev20260905),
four APIs still crash: \CodeIn{tf.nn.conv2d}, \CodeIn{tf.raw\_ops.GatherNd},
\CodeIn{tf.raw\_ops.LSTMBlockCell}, and \CodeIn{tf.raw\_ops.LSTMBlockCellGrad}.
The two LSTM crashes were fixed upstream between the September and
November nightlies, independently of our work.
The reproducers for \CodeIn{EncodePng} and
\CodeIn{TensorScatterMax}, \CodeIn{TensorScatterMin}, and
\CodeIn{TensorScatterSub} no longer crash in either nightly.
The corrected APIs raise \CodeIn{InvalidArgumentError}; the
\CodeIn{SoftmaxCrossEntropyWithLogits} reproducer instead returns normally.
On TensorFlow~2.16.2, eight reproducers crash, while the
\CodeIn{tf.nn.conv2d} reproducer reaches the five-minute timeout.
Its input occupies approximately 57\,GB, so this discrepancy with the
original crash finding may depend on available memory.
We therefore distinguish the crashes observed on both nightlies from
this timeout on the evaluated release.
We filled issue reports for the crashes that are still present in
\torch{}.
}

\begin{tcolorbox}[
  colback=gray!10,
  colframe=gray!40,
  boxrule=0.4pt,
  arc=3pt,
  left=6pt,
  right=6pt,
  top=6pt,
  bottom=6pt
]
\textbf{RQ4 Answer.}
\tname{} scales to thousands of real-world APIs, successfully
generating grammars for 99.8\% of them and producing valid inputs for
\rev{69.4\% of the successfully fuzzed APIs}, demonstrating that LLM-based documentation-guided constraint
extraction is practical at scale.
\rev{At this scale, \tname{} also exposed crashes in 25 \torch{} and \tf{}
APIs, including nine TensorFlow APIs. Eight affected APIs still exhibit
failures in the checked nightly versions (seven in PyTorch and one in
TensorFlow). Our fix for the TensorFlow uninitialized-memory disclosure
was merged upstream.}
\end{tcolorbox}

\section{Limitations}
The main limitation of \tname{} is that it relies on
the availability and quality of API documentation.
If the documentation is missing, incomplete, or ambiguous, \tname{} may fail to extract accurate constraints,
leading to lower input validity and fuzzing effectiveness.
\rev{This limitation also affects other documentation-based techniques,
such as DocTer~\cite{docter2022}. Static or dynamic analysis could help
recover constraints from source code or API executions.
Our combination with ACETest~\cite{acetest2023} explores this possibility
by bringing together documentation- and implementation-derived constraints.}

\rev{In the scalability study, \tname{} generated no valid inputs for
172 of the 262 APIs without documentation (65.6\%), but generated at
least one valid input for the remaining 90 (34.4\%).}
This suggests that, even in the absence of documentation, \tname{} can
still extract some constraints from the API signature, which can be
useful to guide the fuzzing process.

\rev{
Our comparison with Centaur (Section~\ref{sec:centaur}) shows a limitation of how \tname{} builds its
grammars, rather than of the constraints it extracts: a grammar allows only the tensor dtypes that the
accepted constraints mention (\texttt{float32} when none does), its numbers have no sign, and its tensors
have at least one dimension.
These limits, not the LLM-extracted constraints, exclude most of the valid inputs that \tname{}'s grammars
reject, and they reduce the variety of dtypes \tname{} generates.
Lifting them requires no change to the constraint extraction: the grammar can allow every supported dtype
and signed numbers, and let the constraints restrict them where the documentation does.
}

\section{Related Work}

We group related work into four areas: (i) general-purpose fuzzing,
(ii) grammar- and language-based fuzzing, (iii) testing of deep
learning (DL) libraries, and (iv) constraint extraction. While each
line of work addresses input generation, they face limitations that
motivate \tname{}.

\textbf{General-Purpose Fuzzing Techniques.}
Classic fuzzers like AFL~\cite{aflfuzz}, libFuzzer~\cite{libfuzzer},
and early efforts~\cite{OGfuzzing} mutate seed inputs guided by
coverage feedback. These approaches are effective for low-level
software, but they struggle with DL APIs due to complex input
constraints, resulting in a low rate of valid inputs and limited code
coverage.

\textbf{Grammar- and Language-Based Fuzzing.}
Grammar-based fuzzing~\cite{Godefroid2008,Hodovan2018,Holler2012}
improves input validity by modeling syntax, but cannot capture
semantic constraints like inter-parameter dependencies. Language-based
fuzzing methods like ISLa~\cite{Steinhofel2023} add semantic checks
via SMT solvers, but suffer from scalability issues.
\fan~\cite{Zamudio2025} extends language-based fuzzing with an
evolutionary algorithm that mutates and evolves candidate inputs,
retaining only those that satisfy specified constraints. It supports
Python-expressible constraints and efficient pruning of invalid
candidates. \tname{} builds on \fan{} by automatically generating its
constrained grammars and constraints directly from API documentation,
relieving developers from manually writing input grammars or
constraints—one of the major bottlenecks in existing language-based
fuzzing workflows.

\textbf{Testing Deep Learning Libraries.}
Several recent efforts focus on fuzzing or testing APIs in DL
libraries such as \torch{} and \tf{}. NNSmith~\cite{nnsmith2023}
generates valid API calls by allowing users to manually specify
high-level constraints on tensors, such as shape compatibility and
dtype. Although effective, this approach requires significant manual
effort and expert knowledge to write meaningful constraints for each
API. In contrast, \tname{} automatically extracts such constraints
from natural-language documentation, making it more scalable and less
labor-intensive. \rev{Our evaluation also includes numerical, scientific, and networking
APIs, although applicability depends on the parameter types and structures
supported by the grammar.}
FreeFuzz~\cite{Wei2022} mines real-world open-source code to extract
DL API usage patterns, including common types and parameter
values. While this helps derive common usage templates, FreeFuzz lacks
fine-grained constraint enforcement and does not generalize well to
rarely used or undocumented APIs. Our approach complements this by
enabling constraint-aware input generation even for sparsely used
APIs.
FlashFuzz~\cite{flashfuzz2026} leverages LLMs to automatically
synthesize API-level test harnesses that can be used
to perform coverage-guided fuzzing of DL libraries. \rev{FlashFuzz generates test harnesses, whereas \tname{} extracts
constraints to guide input generation.}

\textbf{Constraint Extraction Techniques.}
Constraint extraction plays a central role in automated test input
generation. DocTer~\cite{docter2022} is a black-box approach that uses
hand-crafted rules to parse documentation and identify
constraints. Although it achieves moderate accuracy, its rule-based
nature makes it brittle—new or uncommon documentation styles often
lead to missing or incorrect constraints. In contrast, \tname{}
leverages large language models (LLMs), which can generalize better
across variations in documentation and recover richer semantic
relationships.
ACETest~\cite{acetest2023} is a white-box approach that mines
constraints from input validation paths in the library’s
implementation. This requires dynamic execution and code
instrumentation, and it can miss constraints enforced indirectly or
outside explicit checks.
Similarly, Pathfinder~\cite{pathfinder2025} is a gray-box fuzzer that uses program synthesis
to approximate path conditions, guiding input generation towards
new code paths.
\rev{Documentation-based extraction complements these techniques by
capturing high-level requirements that may not be explicitly checked
in the implementation.}
DeepConstr~\cite{deepconstr2024} takes a hybrid approach by observing
runtime errors triggered by invalid inputs, extracting error messages,
and iteratively refining constraints using LLMs and genetic
algorithms. \rev{DeepConstr refines constraints through multiple execution-feedback
cycles. \tname{} extracts constraints from documentation in a single
pass, without executing the target API during extraction.}

\textbf{LLM-based Constraint Extraction Techniques.}
\rev{Xie et al.~\cite{DBLP:conf/saner/XieYJKTZL25} study LLM-based
specification generation from comments and documentation for Java and
Python code. They prompt the model with an API description and up to
60 examples of constraints in a prescribed format; their Python
experiments use DocTer constraints as examples.
\tname{} instead asks the LLM to express constraints as executable Python
logical conditions, allowing relationships beyond those represented by
DocTer's constraint format.}

\rev{Centaur~\cite{centaur2026} combines LLM-proposed rules with
execution-based constraint learning and SMT-based input generation.
Its rule grammar is designed for DL APIs. \tname{} uses Python logical
conditions and a configurable input grammar; our evaluation demonstrates
its use beyond DL libraries, within the supported parameter types and
structures.}
\rev{Our comparison (Section~\ref{sec:centaur}) shows that Centaur's validity comes from executing the library
to learn and check its constraints, rather than from its LLM, while \tname{} takes all its knowledge of an
API from the documentation; the two approaches reach largely different inputs and code, and complement
each other.}

\section{Conclusion}

This paper presented \tname{}, a documentation-guided approach that
leverages large language models to automatically extract input
constraints from API documentation and integrate them into
grammar- and language-based fuzzing workflows.
Rather than introducing a new fuzzer, \tname{} complements existing
fuzzing techniques by enriching them with precise, executable
constraints that are difficult to derive or maintain manually.

Our evaluation across multiple domains, including deep learning,
numerical computing, scientific computing, and networking, shows that
LLM-extracted constraints substantially improve the effectiveness of
automated testing.
When combined with grammar-based fuzzing, \tname{} increases input
validity, pass rates, and valid-input throughput.
When combined with white-box techniques, such as ACETest, \tname{}’s
documentation-derived constraints further improve pass rate and code
coverage, demonstrating that documentation and implementation-based
constraints are complementary rather than redundant.
\rev{Compared with Centaur, a state-of-the-art LLM-based fuzzer that learns its constraints by executing
the library, \tname{} produces valid inputs for more APIs and about ten times more diverse valid inputs
without executing the library before fuzzing, while Centaur reaches higher pass rates with inputs it has
validated by execution.
The two approaches reach largely disjoint inputs and code, which makes combining documentation-derived
constraints with execution feedback a promising direction.}

\rev{Across 2,048 APIs from five Python libraries, \tname{} generates
grammars for 99.8\% and at least one valid input for 1,010 (49.3\%),
without per-API tuning.
It also exposes crashes in 25 PyTorch and TensorFlow APIs, including
nine TensorFlow APIs and a previously unreported uninitialized-memory
disclosure for which our fix was merged upstream.
These results demonstrate the practical value of documentation-derived
constraints for input generation and defect detection, while the
remaining failures highlight limitations in documentation quality,
constraint extraction, and grammar support.}

\rev{Combining documentation-derived constraints with execution feedback
is a promising direction for improving validity while retaining diverse
input generation.}

\section*{Data Availability}

The implementation of \tname{} and the data
used in the evaluation are available in our replication package~\cite{dogfuzz-site}.
\rev{The scripts, protocol and result files of the comparison with Centaur are in its folder
\texttt{analysis/centaur/}.}

\bibliographystyle{ACM-Reference-Format}
\bibliography{main}

\end{document}